\documentclass[twocolumn, resetfootnote]{aastex701}

\usepackage{placeins}
\begin{document}
\title{Accurate stellar properties of early galaxies with JWST/NIRCam and MIRI photometry}

\author[orcid=0009-0002-9692-3899]{Rashi Jain}
\affiliation{National Centre for Radio Astrophysics, TIFR, Post Bag 3, Ganeshkhind,  Pune 411007, India}
\email[show]{rjain@ncra.tifr.res.in}  

\author[orcid=0000-0001-9262-9997]{Christopher N. A. Willmer}
\affiliation{Steward Observatory, University of Arizona, 933 N Cherry Ave, Tucson, AZ 85721, USA}
\email{cnaw@arizona.edu}

\author[orcid=0000-0002-1345-7371]{Yogesh Wadadekar} 
\affiliation{National Centre for Radio Astrophysics, TIFR, Post Bag 3, Ganeshkhind,  Pune 411007, India}
\email{yogesh@ncra.tifr.res.in}

\author[orcid=0009-0002-2173-0953]{Pralay Biswas} 
\affiliation{National Centre for Radio Astrophysics, TIFR, Post Bag 3, Ganeshkhind,  Pune 411007, India}
\email{pbiswas@ncra.tifr.res.in}

\author[orcid=0000-0002-8651-9879]{Andrew J. Bunker} 
\affiliation{Department of Physics, University of Oxford, Denys Wilkinson Building, Keble Road, Oxford OX13RH, U.K.}
\email{andy.bunker@physics.ox.ac.uk}

\begin{abstract}
We present a comprehensive analysis of the effects of adding MIRI filters on derived galaxy properties by spectral energy distribution (SED) modeling via stellar population synthesis (SPS). We combine data from the JADES and SMILES surveys, which provide photometry across 27 HST and NIRCam filters and 8 MIRI filters. We identify 3063 NIRCam sources with counterparts in MIRI within a match radius of 0.5 arcsec. We calculate photometric redshifts of this sample using EAZY but use spectroscopic redshifts when available from JADES DR4. We carry out SED modeling of galaxies using the BAGPIPES software with and without including MIRI photometry. We find that MIRI data enable breaking the age-dust degeneracy in SED modeling by directly probing the rest-frame near-infrared (NIR) bands at redshifts of $z>3$ and provide accurate rest-frame colors. We compare galaxy properties derived from both approaches and find that the stellar mass estimates are not affected by the addition of MIRI photometry to SED modeling, except for very high-mass galaxies. Star formation rates and specific star formation rates and $A_{V}$ i.e., dust content are systematically reduced, and galaxies turn out to be redder and older by the inclusion of MIRI photometry in the SED modeling due to the improved modeling of the low mass stellar population. 

\end{abstract}


\keywords{\uat{Galaxies} {573}--- \uat{Extragalactic astronomy}{506} --- \uat{JWST}{2291} --- \uat{High redshift galaxies} {734} --- \uat{Cosmology}{343}}


\section{Introduction}
Early studies with the James Webb Space Telescope (JWST) have suggested the existence of evolved galaxies with unexpected galactic properties, such as stellar masses, dust content, and star formation within the first 2 billion years of the Universe \citep{Looser_2024, Weibel_2025, Duan_2024, Carnall_2023b}. Predictions using the hierarchical framework of galaxy formation in the $\Lambda$CDM cosmology were limited by the constraints imposed by the restricted wavelength ranges and sensitivities of the Hubble and Spitzer Space Telescopes \citep{Fontana_2026}. The new observations by JWST have expanded the wavelength coverage and depth that can be used to measure the spectral energy distribution (SED) of galaxies. Multi-wavelength observations of galaxies are used to derive photometric redshifts, stellar masses, and other global galactic properties by modeling their SEDs via stellar population synthesis (SPS) \citep{Conroy_2013}. This discovery of massive galaxies in the early universe \citep[e.g.,][]{Labbe_2023, Xiao_2024, Naidu_2022} was followed-up by several works that sought to identify the mechanisms that enabled the formation of these galaxies, e.g., high baryon-to-star conversion efficiency, bursty star formation histories (SFH), and different choices of the initial mass function (IMF) \citep{Boylan-Kolchin_2023, Xiao_2024, Woodrum_2024, Behroozi_2018}. Another possibility is that the stellar masses determined by such studies may be overestimated. The population of quiescent galaxies identified by several studies such as \citet{Baker2025oct, Long_2024, Russell_2025} is also intriguing, and it is important to investigate how these galaxies are already quenched at such early epochs in the universe.   

JWST/NIRCam samples the rest-frame visible wavelengths at redshifts of 3 and greater, which was not possible with earlier observations from the Hubble Space Telescope (HST). Hence, it is now possible to derive properties of high-redshift galaxies by combining JWST/NIRCam photometry across several multi-wavelength filters with ancillary legacy data from HST. Stellar masses of most galaxies are dominated by the population of long-lived, low-mass stars with their emission peaking in the rest-frame J and H bands (1.2--1.6 $\mu$m). These wavelengths are beyond the range accessible to NIRCam ($\lambda$ $\lesssim$ 4.8 $\mu$m) at redshifts of 3 and above, and to provide better constraints on the properties of the stellar composition of galaxies requires adding the rest-frame NIR data to the SED modeling \citep{Dickinson_2003, Conroy_2013}. JWST's Mid Infrared Instrument (MIRI) provides us with access to the rest-frame J-band with unprecedented sensitivity and resolution at these high redshifts. In the observed frame, MIRI filters sample the full range of mid-infrared wavelengths from $5-25$ microns \citep{Wright_2023}, directly sampling the rest-frame J band and providing robust estimates of stellar population and other star formation properties of galaxies at high redshifts.

MIRI photometry is essential for breaking the age-dust degeneracy in SED modeling, as it allows us to probe galaxies in the rest-frame NIR, providing accurate constraints on their age and dust content. MIRI photometry disentangles whether the galaxy SEDs are red due to their high dust content or because they are dominated by older stellar populations. Without MIRI photometry, the observed red rest-frame optical colors are often incorrectly attributed to high dust attenuation, favoring heavily attenuated models whose continuum flux ($f_\nu$) rises rapidly with wavelength, since no data constrain the rest-frame NIR fluxes. To compensate for this high attenuation, the models fitted without MIRI require a larger intrinsic UV luminosity, implying more ongoing star formation and hence a higher SFR, and the elevated rest-frame optical–NIR continuum implies a higher stellar mass. Earlier JWST studies reporting high stellar masses of the galaxies in the early universe derived galaxy properties using only JWST/NIRCam observations, supplemented by a few ancillary HST observations, via SPS modeling \citep{Labbe_2023, Carnall_2023b}, probing rest-frame UV and optical wavelengths. Further studies have demonstrated that combining MIRI photometry with NIRCam and HST photometry results in systematically reduced derived stellar masses compared to SED modeling based on NIRCam and HST data alone \citep{Tao_Wang_2025, Papovich_2023, Williams_2023}, as MIRI photometry provides accurate measurements of the low-mass stellar population of galaxies. However, \citet{Tao_Wang_2025, Papovich_2023} rely only on broad-band data from JWST/NIRCam, and more recent work suggests that the overestimation of stellar masses is mitigated by the dense coverage of rest-frame medium bands of JWST/NIRCam even without MIRI photometry \citep{Williams_2023, Helton_2025, Duan_2026}.

On the other hand, a study by \citet{Lopez-Corredoira_2026} indicates that MIRI photometry is essential for deriving accurate ages of high-redshift galaxies. The majority of such studies focus on accurate measurements of stellar mass and its effects on the derived galaxy stellar mass function (GSMF) \citep{Tao_Wang_2025}. At $z \gtrsim 3$, MIRI photometry is also essential for inferring rest-frame $U-V$ and $V-J$ colors, which are often used to distinguish reddened star-forming galaxies from quiescent galaxies \citep{Wuyts_2007}, since MIRI directly probes the rest-frame $J$ band. The inclusion of MIRI photometry in SED modeling also induces systematic, interconnected differences in other derived SPS properties. Some studies highlight that MIRI photometry is crucial to detect quiescent galaxies, as it helps break the age-dust degeneracy in SED modeling \citep{Alberts_2024b}. A detailed study of massive and quiescent galaxies presented by \citet{Lisiecki_2026}, using data from the Cosmic Evolution Early Release Science Survey (CEERS) \citep{Finkelstein_2022} also shows how MIRI photometry is required to get a complete census of quiescent galaxies. This also impacts our understanding of the cosmic star formation rate density (CSFRD) at these early epochs in the universe \citep{Annunziatella_2025}. Studies by \citet{Lyu_2024}, followed by \citet{G_Rieke_2025} also explore the effects of the obscured AGN fraction on the colors of a galaxy's SED and thereby the derived SPS properties.

A detailed analysis examining the effect of MIRI photometry on the calculation of stellar masses estimated from SED modeling using the software Prospector \citep{Johnson_2021, Wang_2024} was carried out by \citet{Duan_2026}. That work used the NIRCam photometry from the JWST Advanced Deep Extragalactic Survey (JADES) \citep{Rieke_2023b, Eisenstein_2026} data release DR5 \citep{Robertson_2026,Johnson_2026,Eisenstein_2026} and new measurements (by the JADES team) of Systematic Mid-infrared Instrument Legacy Extragalactic Survey (SMILES) galaxies \citep{Alberts_2024, Rieke_2024}, supplemented by data coming from parallel observations taken simultaneously with the NIRCam imaging \citep{Eisenstein_2026}. Their main conclusion is that for the vast majority of galaxies, the estimated stellar masses, including or not including MIRI data are of the same magnitude as the uncertainties. In this paper, we use the JADES DR5 and original SMILES \citep{Alberts_2024, Rieke_2024} catalogs to examine the effect of adding MIRI photometry on SPS properties of galaxies that are obtained from the SED fitting using the SED modeling code BAGPIPES \citep{Carnall_2018}. Instead of focusing on a few specific SPS parameters, we provide a comprehensive analysis of the systematic effects on the jointly derived vast parameter space of SPS properties by including MIRI photometry in SED modeling and their correlations with one another. For example, we investigate the effects of adding MIRI photometry on star formation properties of galaxies such as the specific star formation rate (sSFR), which is not an integrated quantity unlike the stellar mass. We also study how galaxy distributions change in the rest-frame UVJ diagram, which has long been used as a proxy for identifying quiescent, dusty, and non-dusty star-forming galaxies \citep{Williams_2009, Whitaker_2011}. We further provide a detailed discussion of a unique massive and quiescent population of galaxies identified in our study and how MIRI photometry is essential to break the age-dust degeneracy in SED modeling.

This paper is organized as follows: in Section~\ref {sec:dataset}, we discuss the data used in our analysis. In Section~\ref {sec:methods}, we describe our methods of deriving photometric redshifts and SPS parameters. We present our analysis and derived results in Section~\ref{subsec:a&r}. We provide a detailed discussion and implications of our study in Section~\ref{sec:Discussion}. We close with a summary of our main results in Section~\ref{sec:summary}. We assume a standard cosmological model with $\Omega_M = 0.3$, $\Omega_\Lambda = 0.7$, and Hubble constant $H_0 = 70$ km s$^{-1}$ Mpc$^{-1}$ throughout this paper.

\begin{figure*}
\centering
\includegraphics[width = 0.31\textwidth]{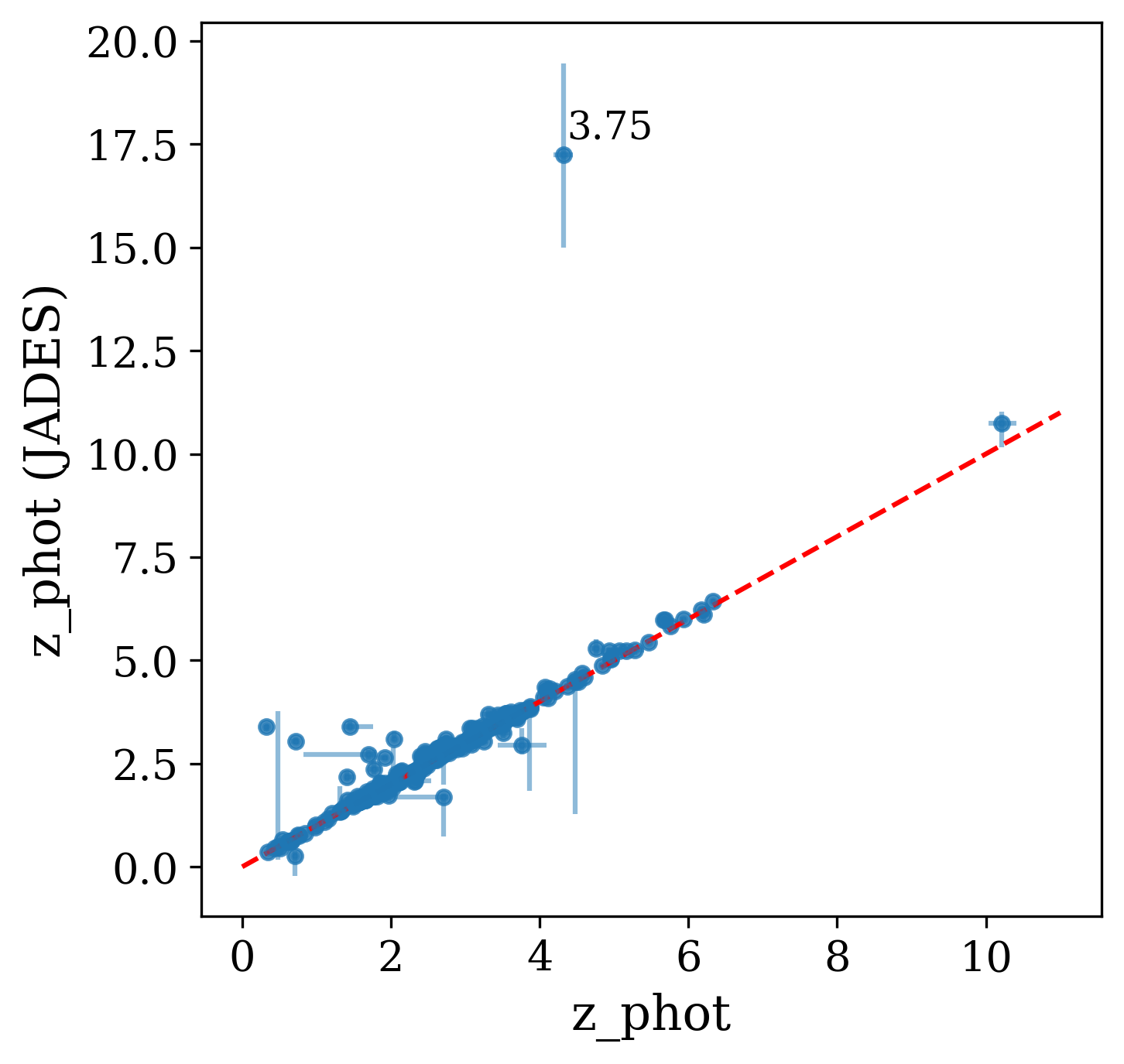}
\includegraphics[width = 0.31\textwidth]{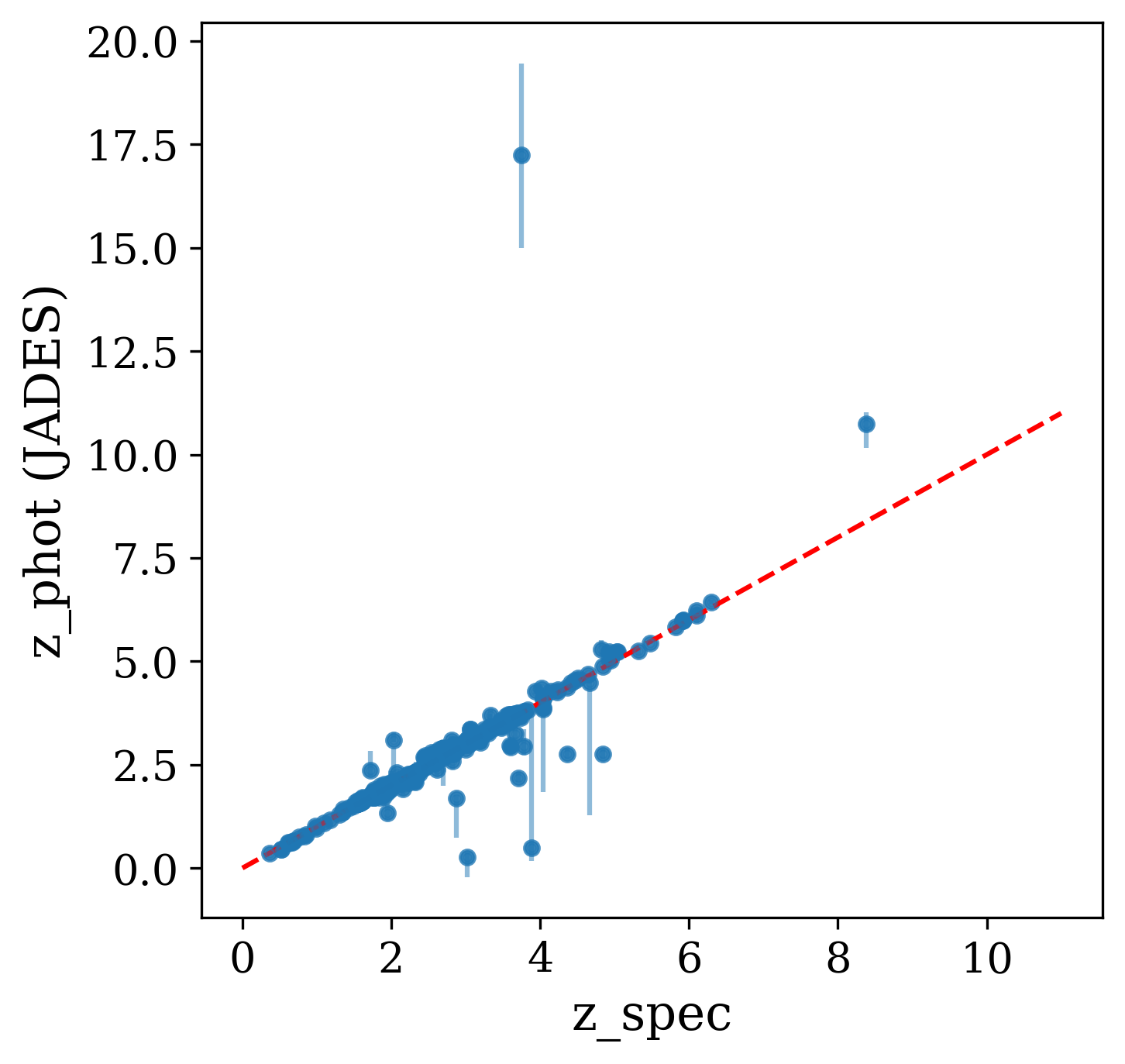}
\includegraphics[width = 0.3\textwidth]{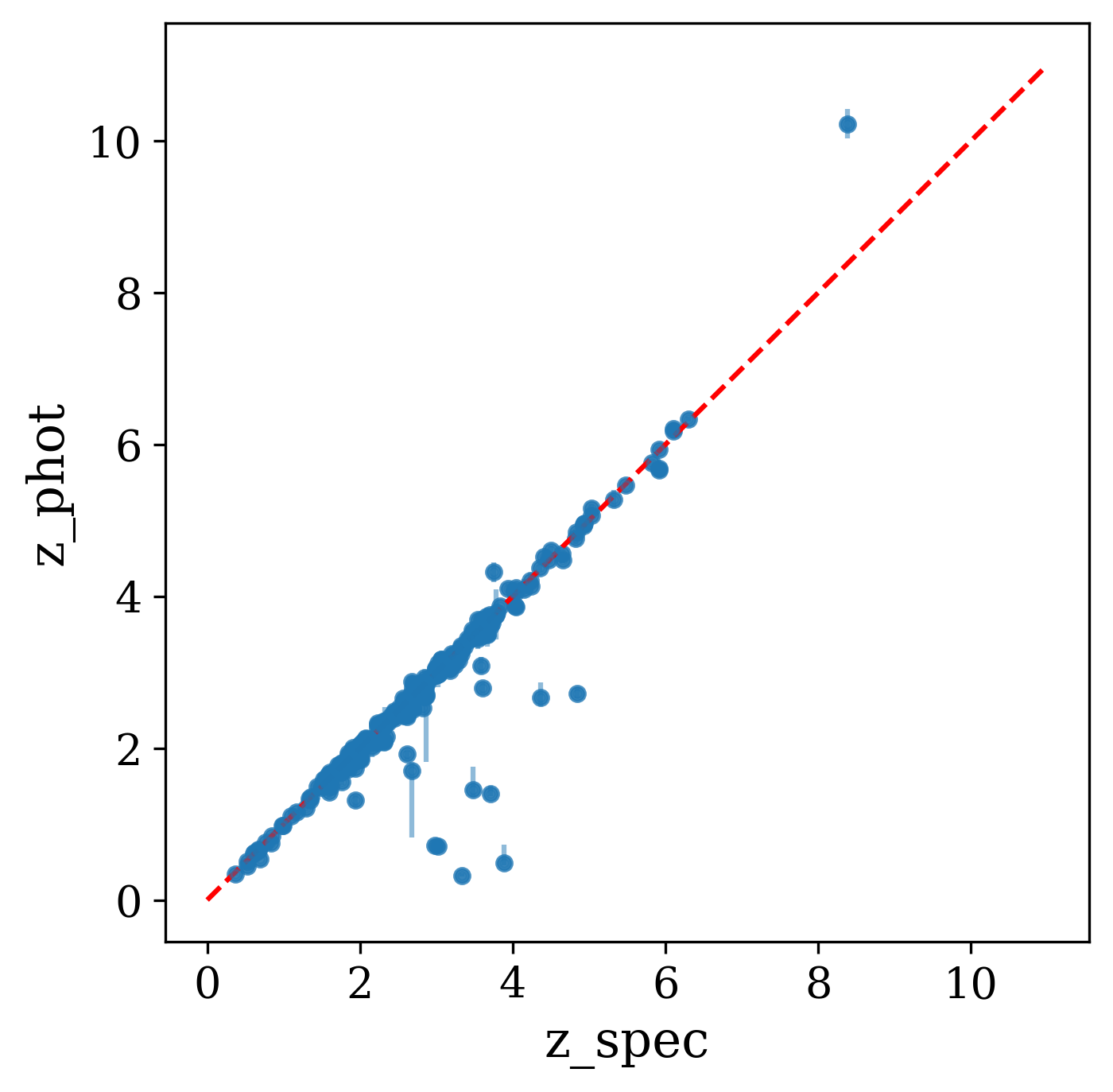}
\caption{The left panel shows the comparison between the photometric redshifts derived using EAZY by the JADES team (z\_phot (JADES)) and our photometric redshifts also using EAZY (z\_phot), where the majority are in agreement with each other within the error bars, except for one catastrophic outlier for which we have marked its JADES spectroscopic redshift. The middle and rightmost panels show the comparison of z\_phot (JADES) and z\_phot with the spectroscopic redshift (z\_spec) when available. For both cases, the photometric redshifts are in agreement with their spectroscopic redshifts. For outliers, spec-z are typically higher than the photometric redshifts.}
\label{fig:redshifts}
\end{figure*}

\section{Dataset} 
\label{sec:dataset}
We use data from the JWST Advanced Deep Extragalactic Survey (JADES) \citep{Rieke_2020, Bunker_2020, Eisenstein_2026, Rieke_2023b} data release 5 \citep{Johnson_2026, Robertson_2026} which provides photometry in 18 NIRCam broad- and medium-band filters (F070W, F090W, F115W, F150W, F162M, F182M, F200W, F210M, F250M, F277W, F300M, F335M, F356W, F410M, F430M, F444W, F460M \& F480M) over a footprint of 469 arcmin$^{2}$ \citep{Eisenstein_2026} in the GOODS-South field. The dataset also contains photometry from legacy HST observations \citep{Giavalisco_2004} in 5 filters of HST/ACS (F435W, F606W, F775W, F814W, \& F850LP) and 4 filters of HST/WFC3 (F105W, F125W, F140W, \& F160W), enriching the catalog by providing coverage across a large spectral range. This dataset combines JWST data from other surveys carried out in the region,  such as the JWST Extragalactic Medium-band Survey (JEMS) \citep{Williams_2023} and FRESCO \citep{Oesch_2023}. Due to the improved deblending and deeper imaging compared to previous data releases, JADES DR5 provides a photometric catalog of as many as 304366 sources across different circular and Kron apertures \citep{Kron_1980}. JADES DR5 also provides photometric redshifts for all sources \citep{Hainline_2024, Hainline_2026} derived via the photometric redshift modeling code EAZY \citep{Brammer_2008} using circular and Kron apertures. Small circular apertures provide accurate colors by minimizing contamination from background sources. However, for large, extended sources, circular apertures tend to underestimate the amount of flux, which can be mitigated by using variable-sized Kron apertures. We use Kron aperture photometry to derive photometric redshifts and compare them with Kron aperture-derived photometric redshifts from the JADES catalog (Fig~\ref{fig:redshifts}). We also use robust spectroscopic redshifts for our sample when available, as provided by \citet{Curtis-Lake_2026, Scholtz_2026} in JADES DR4, which includes galaxies from previous JADES NIRSpec data releases \citep{Bunker_2024, Eugenio_2025}.

We use mid-infrared MIRI data from data release 1 (DR1) of the Systematic Mid-infrared Instrument Legacy Extragalactic Survey (SMILES) \citep{Alberts_2024, Rieke_2024}. SMILES uses all 8 MIRI broad-band filters (F560W, F770W, F1000W, F1280W, F1500W, F1800W, F2100W, \& F2550W) sampling a broad range of wavelengths of 5-25 microns in the observed frame. 
We use the SMILES DR1 photometry for our analysis, which is uniform across the entire field of coverage. The SMILES DR1 catalog contains photometry for 3096 MIRI-detected sources over a footprint of $\sim30$ arcmin$^2$, which fully overlaps the JADES GOODS-S NIRCam photometry. We use the Kron photometry for MIRI-detected sources from the SMILES DR1 catalog in our analyses. Taken together, these varied datasets provide photometry in up to 31 filters and span the entire UV, optical, near-infrared, and mid-infrared bands.

\section{Methods} \label{sec:methods}
\subsection{Sample selection and photometric redshifts}
\label{subsec:sample}
We perform a cross-match between the 3096 MIRI-detected sources from SMILES DR1 and NIRCam-detected sources from the JADES DR5 catalog. We identify 3063 JADES DR5 objects with counterparts in the MIRI dataset within a cross-match radius of 0.5 arcsec based on the least angular separation. We choose this cross-match radius given the broader PSF of MIRI filters; a similar radius has been used in previous MIRI–NIRCam cross-matches \citep[e.g.,][]{Lisiecki_2026, Bulichi_2026}. We visually inspected and confirmed that all of these sources in the NIRCam and MIRI filters are individual galaxies, not other galaxy sub-components mistaken for distinct sources. For cross-matched sources, we compile a merged catalog using the JADES HST and NIRCam photometry and the SMILES DR1 data. 

We use EAZY \citep{Brammer_2008} to derive the photometric redshifts of these galaxies. EAZY derives photometric redshifts using a frequentist approach, where it fits a linear combination of flexible stellar population (FSPS) templates \citep{Conroy&Gunn_2010, Conroy_2010} to the observed photometry across different filters and generates synthetic spectra using a $\chi ^{2}$ minimization approach. Based on the best-fit model spectrum, it derives photometric redshifts and uses bootstrapping to estimate the errors on the output photometric redshift. We use the input HST/ACS + NIRCam + MIRI photometry from our final sample catalog as inputs in EAZY, and provide a 5\% noise floor for any systematic uncertainties in the photometry \citep{Boyer_2022}. We remove objects with failed EAZY fits (flagged with negative redshift or $\chi^{2}$ values) due to poor photometry, leaving us with a catalog of 3022 objects. Among these sources, 534 lie at $z>3$ and this number is further reduced to 509 after applying a quality cut of a reduced $\chi^{2}$ of less than 5. 

We further remove 11 sources that are not covered by the footprint of NIRCam observations in any of the long-wavelength (LW) filters (F277W, F356W \& F444W). Robust spectroscopic redshifts (grade A or B) are available for 364 sources from JADES DR4 \citep{Curtis-Lake_2026, Scholtz_2026} for our cross-matched sample, of which 115 sources lie at $z>3$. For our study, we always use spectroscopic redshifts when available and otherwise photometric redshifts. Our final sample consists of 115 galaxies with spectroscopic redshifts and 403 with photometric redshifts for $z>3$, with a total of 518 galaxies. 

\subsubsection{Quality of EAZY photometric redshifts}
We also compare our EAZY redshifts (obtained by including MIRI photometry) and JADES photometric redshifts with robust spectroscopic redshifts when available from JADES DR4 \citep{Curtis-Lake_2026,Scholtz_2026}. We find that for both cases (our photo-z and JADES photo-z), $\sim97$ \% of objects have similar photometric redshifts (Fig.~\ref{fig:redshifts}) compared to their JADES DR4 spectroscopic redshifts with $(|z_{phot} - z_{spec}|)/(1 + z_{spec}) < 0.2$, and the majority of outliers are the same objects. This shows that MIRI photometry has little effect on photometric redshifts derived via SED modeling. Upon visual inspection of the EAZY SED of outliers, we find that the confusion in photometric redshifts arises due to the incorrect identification of the Lyman and Balmer breaks and emission lines, plausibly arising due to the presence of an AGN \citep{Lyu_2024}. 

Similarly, comparing our photometric redshifts with the EAZY photometric redshifts provided by JADES DR5 for the full redshift range reveals that $\sim97\%$ of objects have similar photometric redshifts (see left panel of Fig~\ref{fig:redshifts}), with only one catastrophic outlier for which the JADES photometric redshift has a very high value of $\sim17$ and our photometric redshift estimate is rather moderate and near its spectroscopic redshift of 3.75. We calculate the normalized median absolute deviation (NMAD) for our EAZY-derived and JADES photometric redshifts relative to the spectroscopic redshifts, and it turns out to be 0.009 and 0.012, respectively. We also calculate galaxy redshifts using EAZY with only HST + NIRCam photometry and compare the results with the redshifts derived by including MIRI photometry. We find that the EAZY output redshift is similar for more than $\sim92$\% of the sources when including and not including MIRI data in the SED modeling, which is expected as redshift should not be affected by adding extra longer-wavelength filters. Finally, we use our EAZY photometric redshifts, derived using HST + NIRCam and MIRI photometry, in our analysis of sources without robust spectroscopic redshifts.

\begin{figure*}
\centering
\includegraphics[width = 0.49\textwidth]{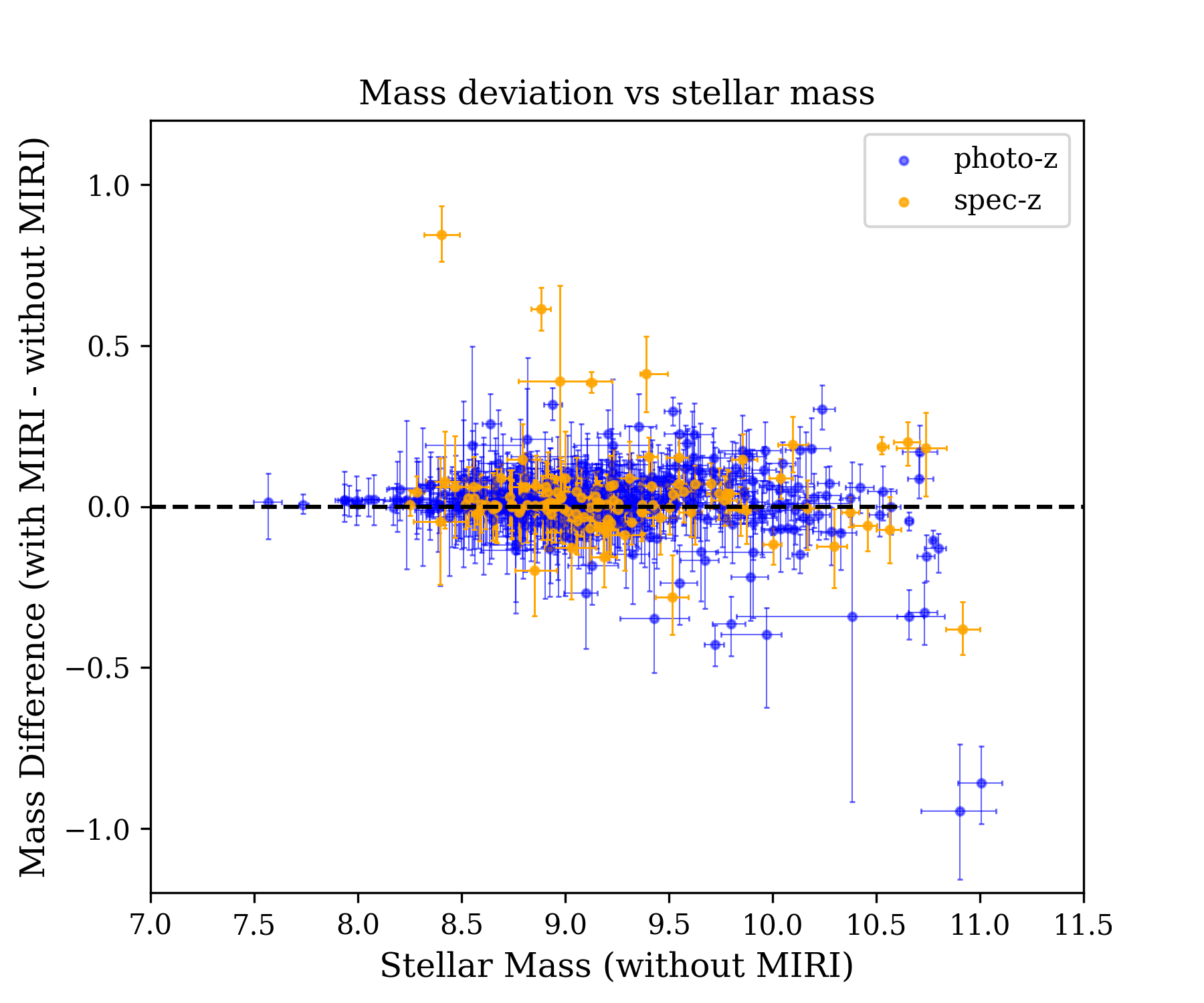}
\includegraphics[width = 0.49\textwidth]{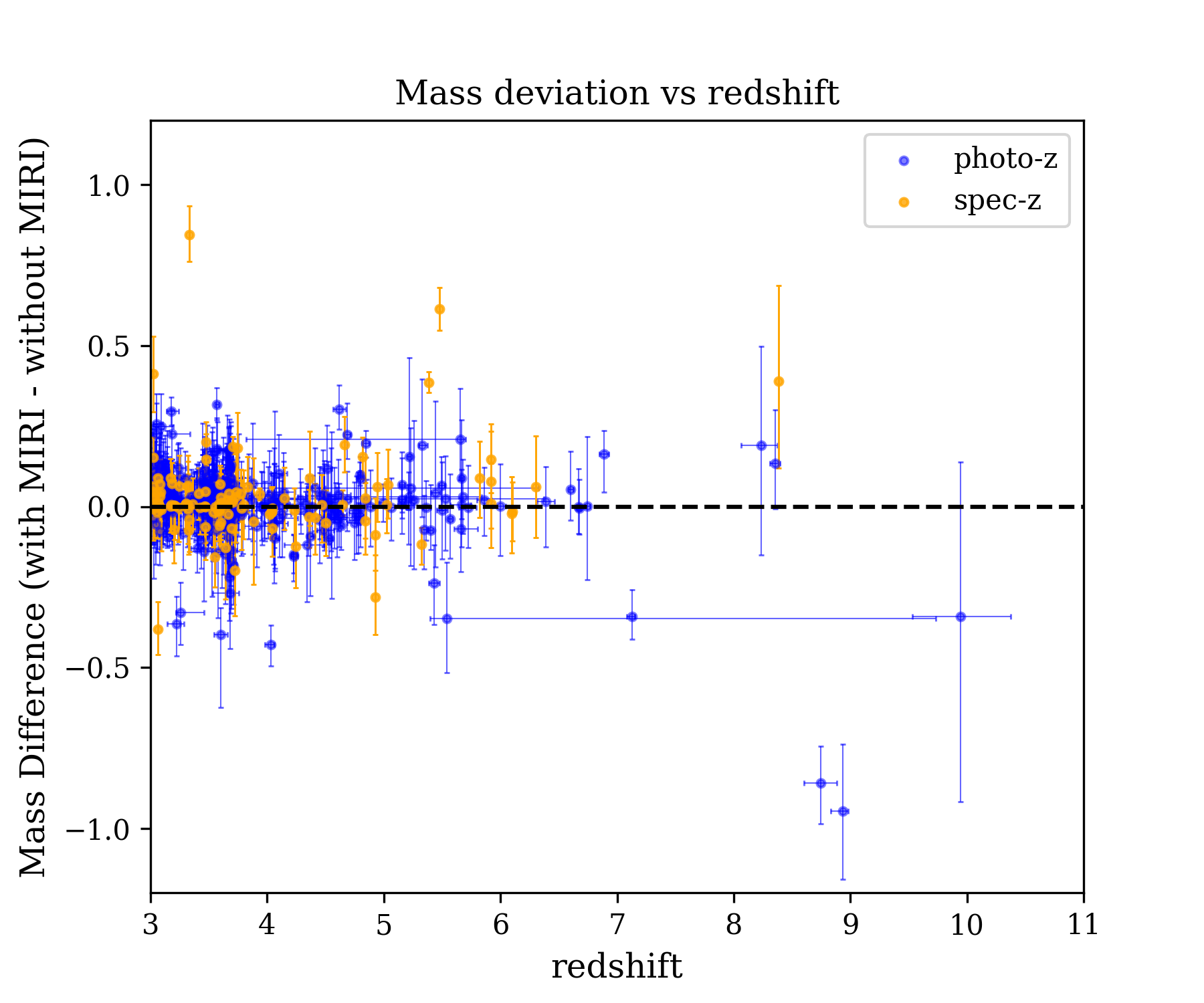}
\caption{The left panel shows the difference in log stellar mass as calculated (with MIRI - without MIRI) with respect to the stellar masses of the galaxies as derived in SED modeling without incorporating MIRI photometry. In the right panel, the same difference in stellar masses is shown on the y-axis with respect to our derived EAZY redshift for our sample of galaxies. Orange points correspond to the galaxies with robust spectroscopic redshifts, and the rest of the galaxies with photometric redshifts are plotted as blue points.}
\label{fig:mass_diff}
\end{figure*}

\subsection{SED modeling with BAGPIPES}
\label{sec:SED_modelling}

\begin{deluxetable*}{cccc}
\tablecaption{Summary of BAGPIPES Prior Distributions and Model Parameters.
\label{tab:bagpipes_priors}}
\tablehead{
\colhead{\textbf{Parameter}} & \colhead{\textbf{Description}} & \colhead{\textbf{Prior Distribution}} & \colhead{\textbf{Range/Value}}
}
\startdata
\sidehead{Delayed Exponential SFH}
$age$ [Gyr] & Time since SF began & Uniform & [0.03, 10.0] \\
$\tau$ [Gyr] & SFH timescale & Uniform & [0.01, 10.0] \\
$\log_{10}(M_{\text{formed}}/M_{\odot})$ & Total formed stellar mass & Uniform & [4.0, 15.0] \\
$Z/Z_{\odot}$ & Stellar metallicity & Uniform & [0.01, 2.5] \\
$t_{bc}$ [Gyr] & Birth cloud duration & Fixed & 0.01 \\
\sidehead{Dust Attenuation (Calzetti)}
$A_V$ [mag] & V-band attenuation & Uniform & [0.0, 5.0] \\
\sidehead{Nebular Emission}
$\log_{10} U$ & Ionization parameter & Uniform & [$-$5.0, $-$2.0] \\
\sidehead{Redshift}
$z$ & Photometric/spectroscopic redshift & Gaussian & $\mu=z_{\rm
 EAZY}$, $\sigma=0.1$ (photo-$z$) \\
& & & $\mu=z_{\rm spec}$, $\sigma=0.001$ (spec-$z$) \\
\enddata
\tablecomments{This table provides the detailed priors used in our SED modeling with BAGPIPES, including the parameter name, its meaning, the shape of the prior, and the range of values. For photometric redshift, $\mu$ is the mean of the Gaussian prior on the input redshift and $\sigma$ is the standard deviation.}
\end{deluxetable*}

We carry out stellar population synthesis (SPS) using the \texttt{BAGPIPES} \citep{Carnall_2018} SED modeling code to derive SPS properties of galaxies. We derive properties for the full sample (over the entire redshift range) that may be used for future studies. We provide output catalogs for with MIRI and without MIRI cases along with this paper in a Zenodo repository\footnote{\url{https://doi.org/10.5281/zenodo.25562625}} (see Appendix~\ref{appendix:data_products}). For our spectral energy distribution (SED) modeling we adopt the Kron \citep{Kron_1980} HST + NIRCam photometry with a Kron parameter of 2.5 (PSF matched to the resolution of F444W) from the JADES DR5 photometric catalog and MIRI photometry from the SMILES DR1. The Kron parameter of 2.5 ensures that the Kron ellipsoidal apertures completely cover the extended sources. BAGPIPES provides a framework to model the observed photometry by sampling the input parameter space (such as stellar mass, redshift, age, metallicity) using Bayesian inference and deriving posteriors for SPS parameters, allowing the user to set priors and ranges for the input parameters. It uses the 2016 version of the BC03 \citep{Bruzal&Charlot_2003} simple-stellar-population templates and a Kroupa IMF \citep{Kroupa_2002}. We model the galaxies' star formation history (SFH) by assuming a parametric delayed exponential SFH ($te^{-t/\tau}$) where $\tau$ is the timescale of the decrease of star formation in the galaxy. We model the dust using the Calzetti law \citep{Calzetti_2000} and derive the absolute attenuation in the V band ($A_{V}$) due to dust, which acts as a proxy for the amount of dust in the galaxy. We also include nebular continuum and line emission by modeling the logarithm of the ionization parameter from the birth clouds. We also include the difference between the ages of young and old stellar populations of 0.01 Gyr by setting the parameter t\_bc to 0.01 Gyr, which is also the maximum age of the stellar birth clouds. The t\_bc parameter ensures that star formation is modeled self-consistently, as the dust properties in the hot star-forming regions differ from those in the other regions. 

In Table \ref{tab:bagpipes_priors} we present the types and ranges of the priors used as inputs to the BAGPIPES modeling for the different SPS parameters. In our modeling, we consider two cases: using the photometry comprising HST+NIRCam only and HST+NIRCam+MIRI (hereafter wMIRI and w/oMIRI, respectively). For consistency, we fix the input redshifts for both cases (wMIRI and w/oMIRI) and apply a Gaussian prior centered on the given input redshifts. For objects with robust spectroscopic redshifts in the JADES DR4 catalog (grade A or B), we use spectroscopic redshifts, and EAZY-derived photometric redshifts for the rest of the objects, as described in the previous subsection. We also constrain the Gaussian prior to 1$\sigma$ width (the redshift\_sigma parameter) of 0.001 and 0.1 for the spectroscopic and photometric redshifts, respectively. We construct two distinct output catalogs of SPS parameters, which we provide as additional data products with this paper. We carry out our analyses on the two output catalogs, which we explain in detail in Section~\ref{subsec:a&r}.

\section{Analysis and results} \label{subsec:a&r}
Prior works have shown that the addition of MIRI photometry does not impact the stellar mass estimates for redshifts $z\lesssim9$ \citep{Duan_2026, Helton_2025, Williams_2023}. The main goal of this paper is to determine whether the inclusion of MIRI photometry impacts the measurement of other physical quantities derived from the SED modeling. In particular, we will examine how the inclusion of MIRI photometry affects the estimates of the SFR, the specific star formation rate (sSFR), dust mass and rest-frame colors, given the improved constraints on SED modeling when including MIRI photometry.

\subsection{Comparison of derived SPS parameters}
\label{subsec:comparison}

\subsubsection{Stellar masses}
\label{subsec:mass_comparison}
\begin{figure}
  \centering
  \includegraphics[width=0.47\textwidth]{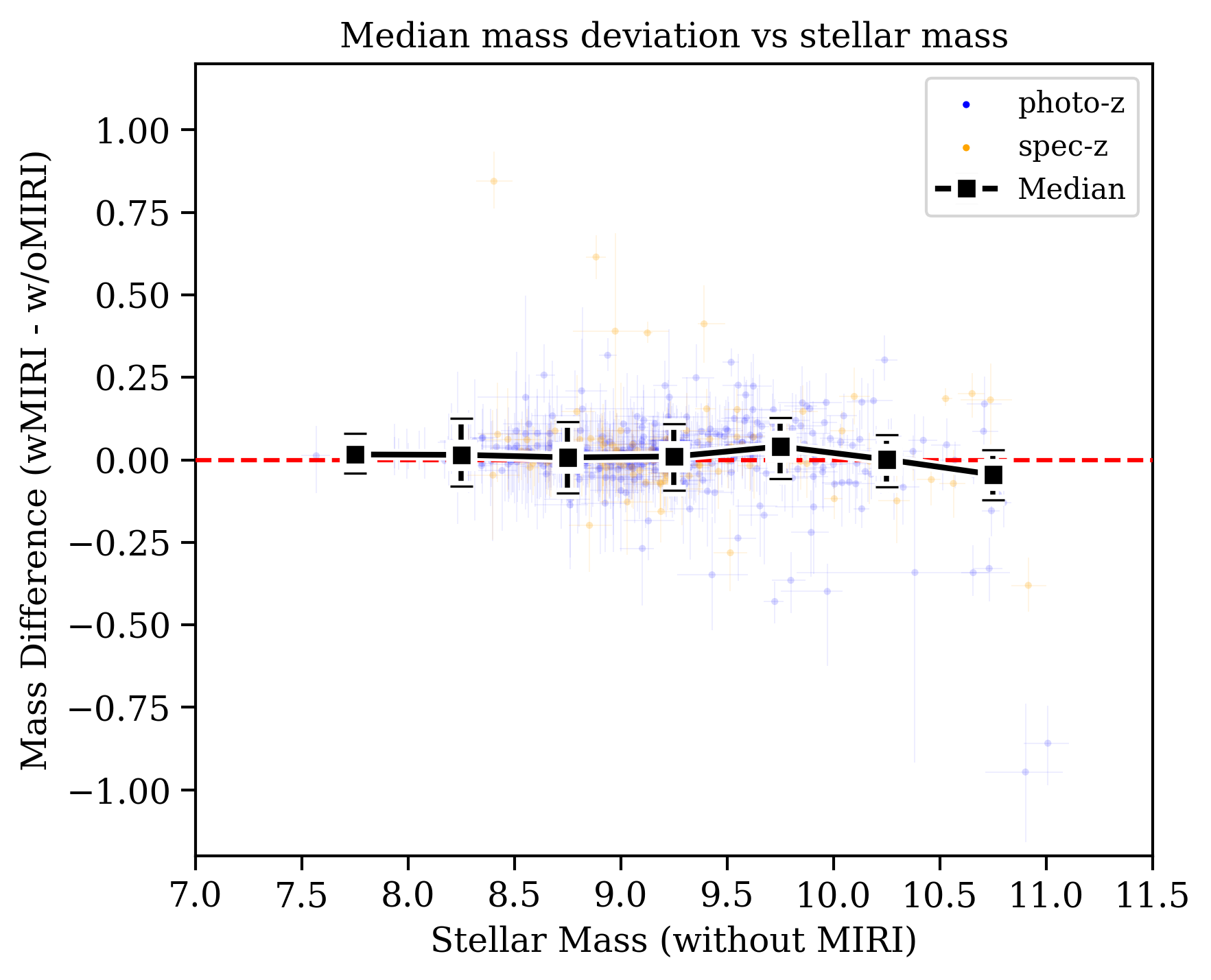}
  \caption{The median difference in log stellar masses (wMIRI - w/oMIRI) with respect to stellar masses of galaxies for w/oMIRI case in the stellar mass bins of $\Delta \log(M_\star/M_\odot) = 1$. The error bars represent the 16th and 84th percentiles of the median stellar masses. The red horizontal line corresponds to the mass difference of $\Delta \log(M_\star/M_\odot) = 0$.}
  \label{fig:median_mass}
\end{figure}

\begin{figure*}
  \centering
  \includegraphics[width=0.45\textwidth]{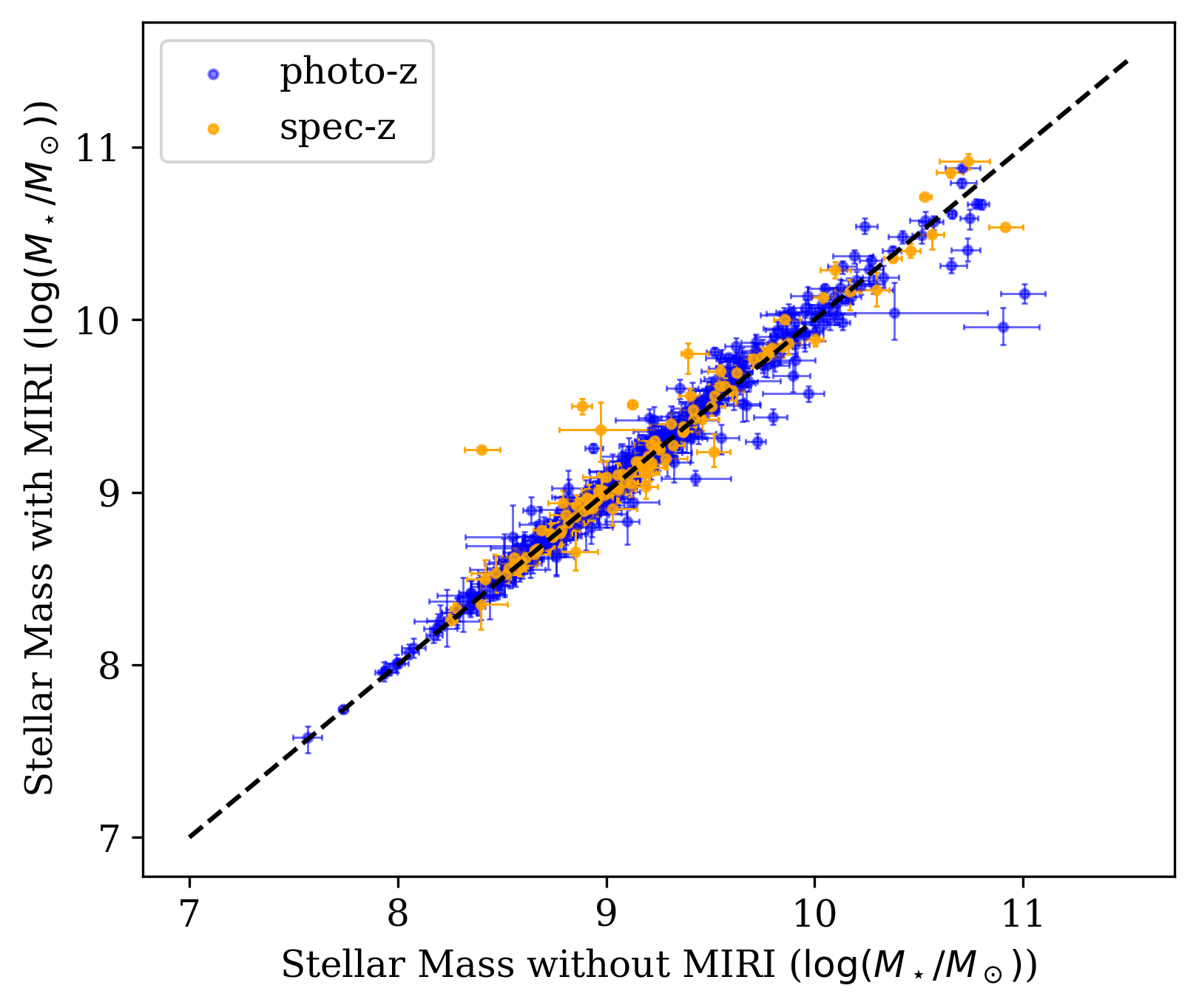}
  \includegraphics[width=0.45\textwidth]{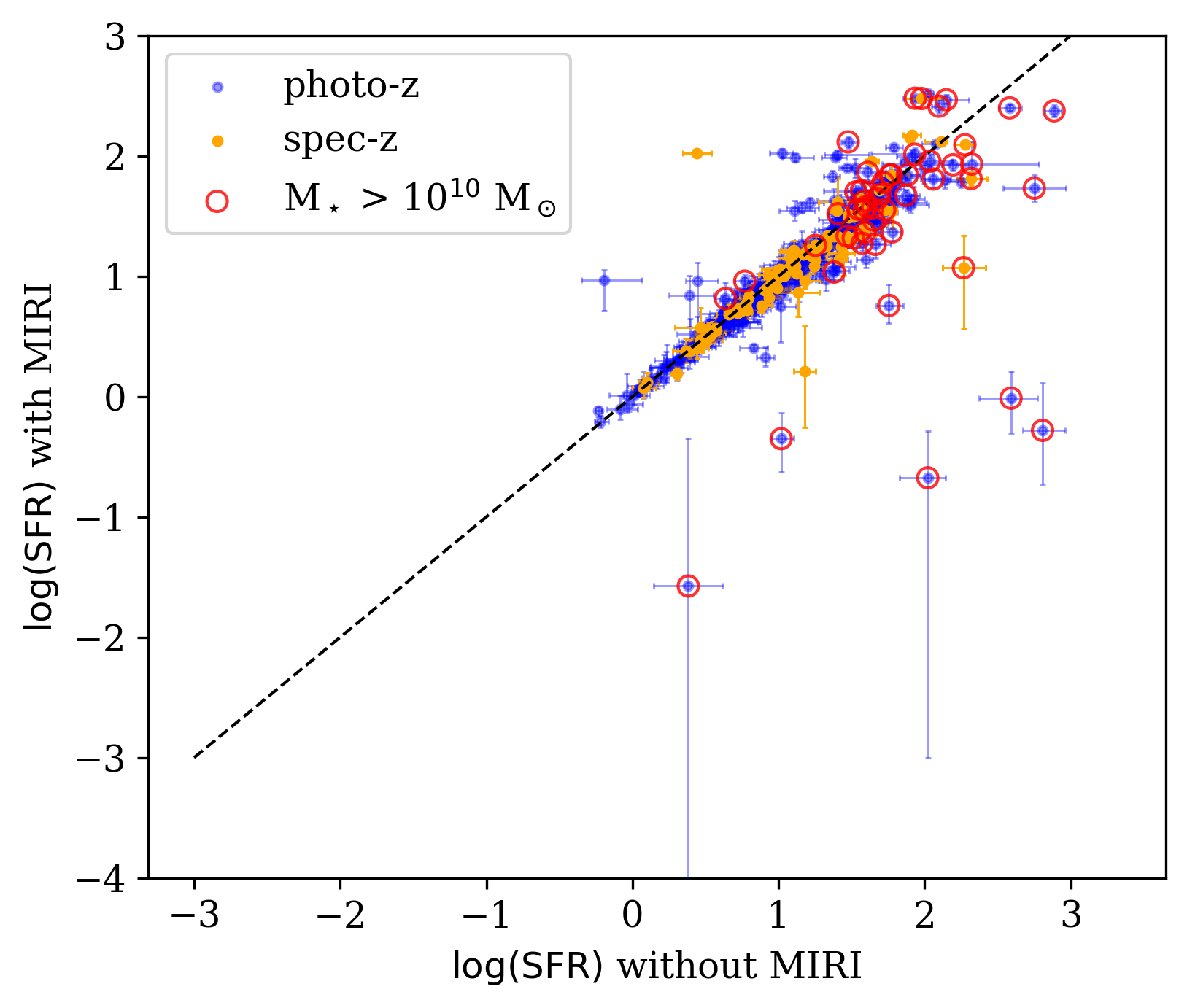} 
  \includegraphics[width=0.45\textwidth]{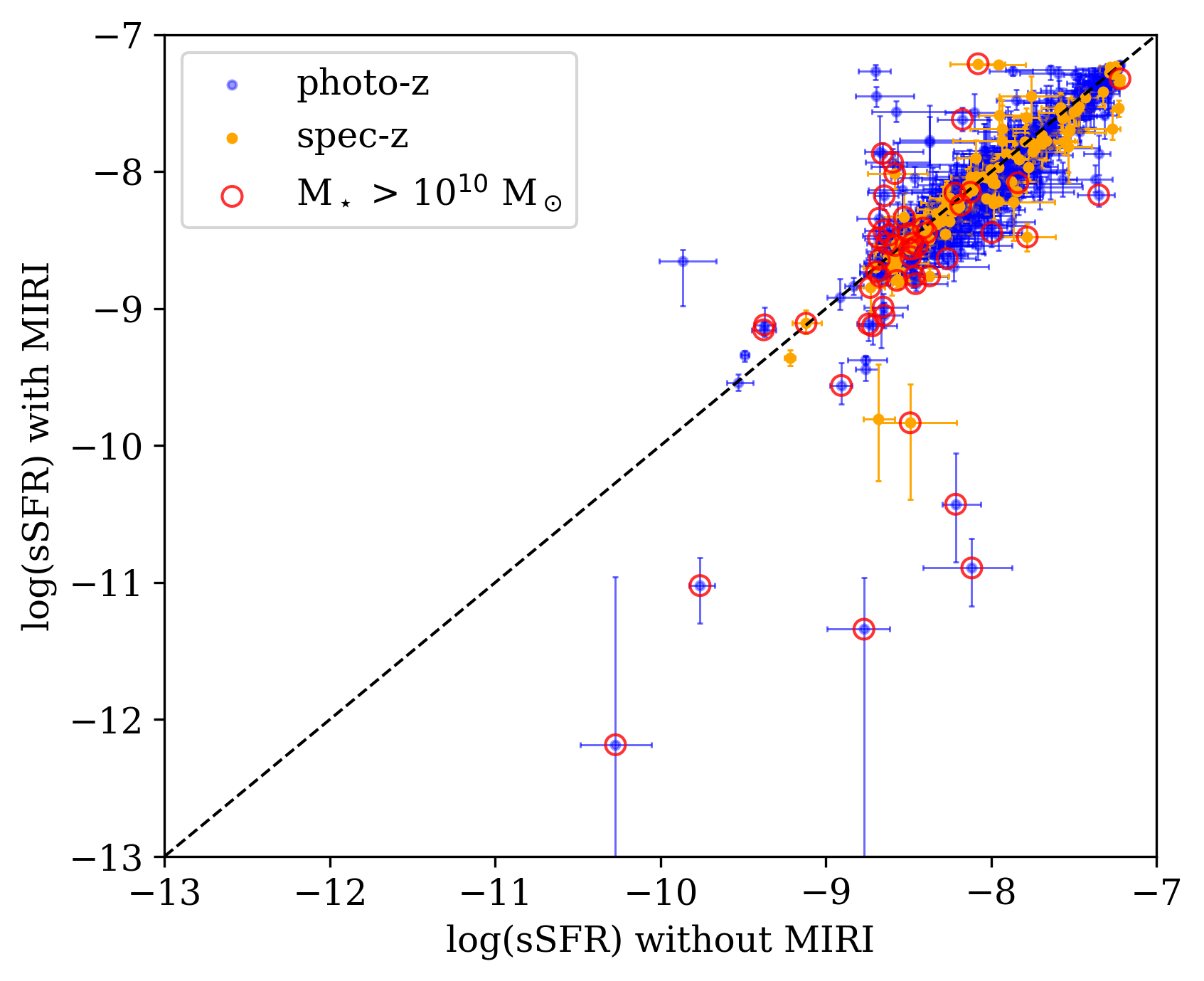}
  \includegraphics[width=0.45\textwidth]{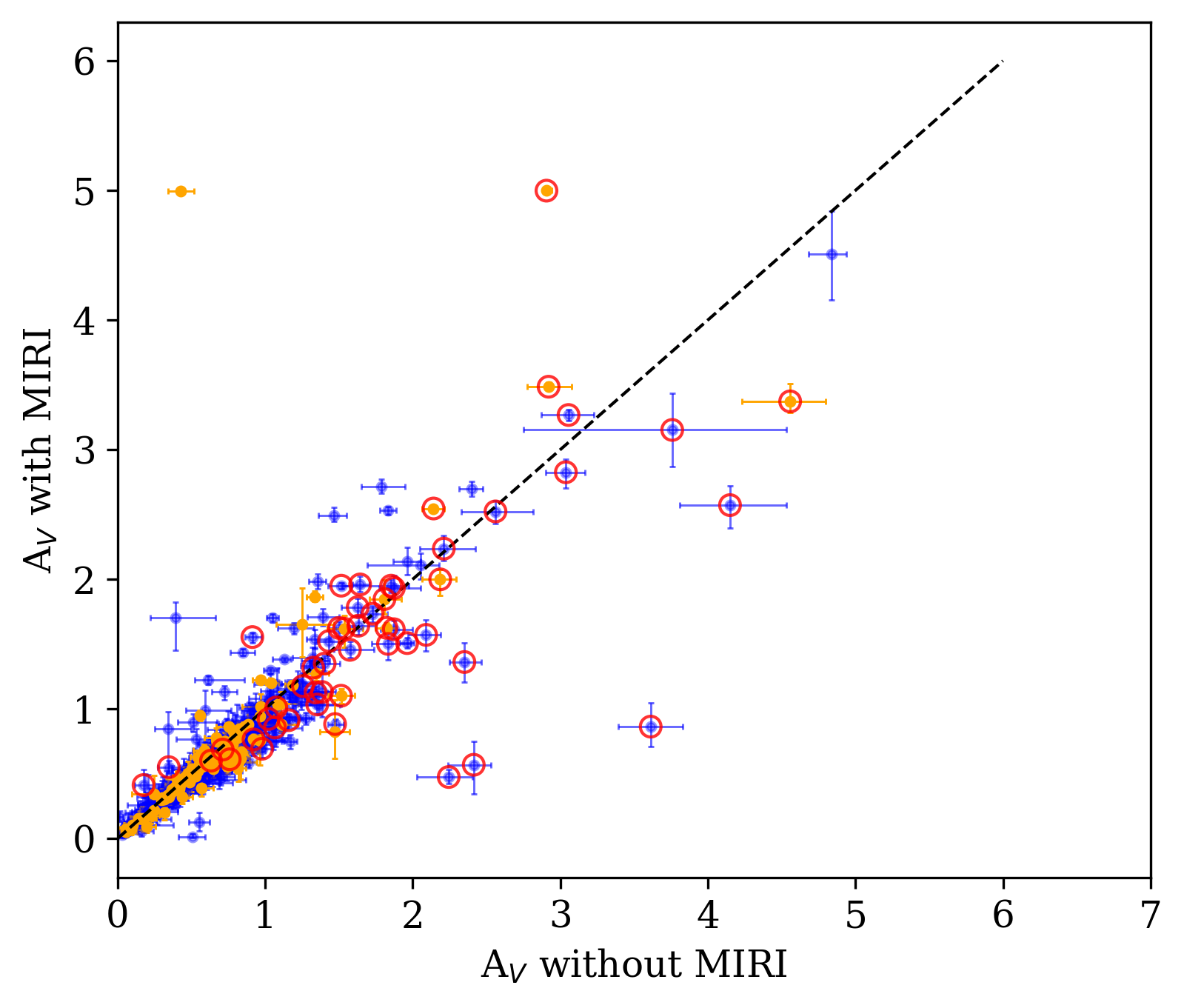} 
  \includegraphics[width=0.46\textwidth]{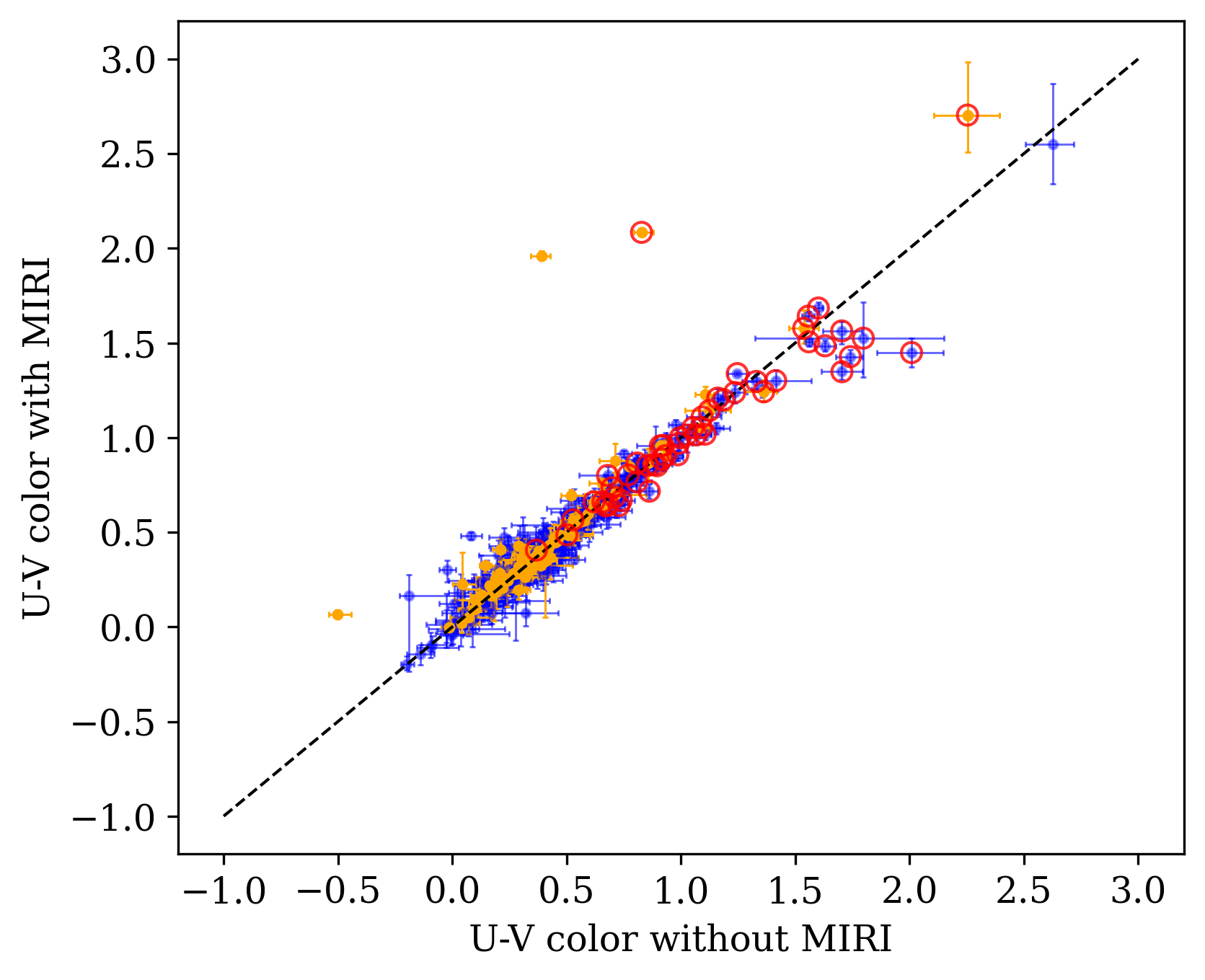}
  \includegraphics[width=0.45\textwidth]{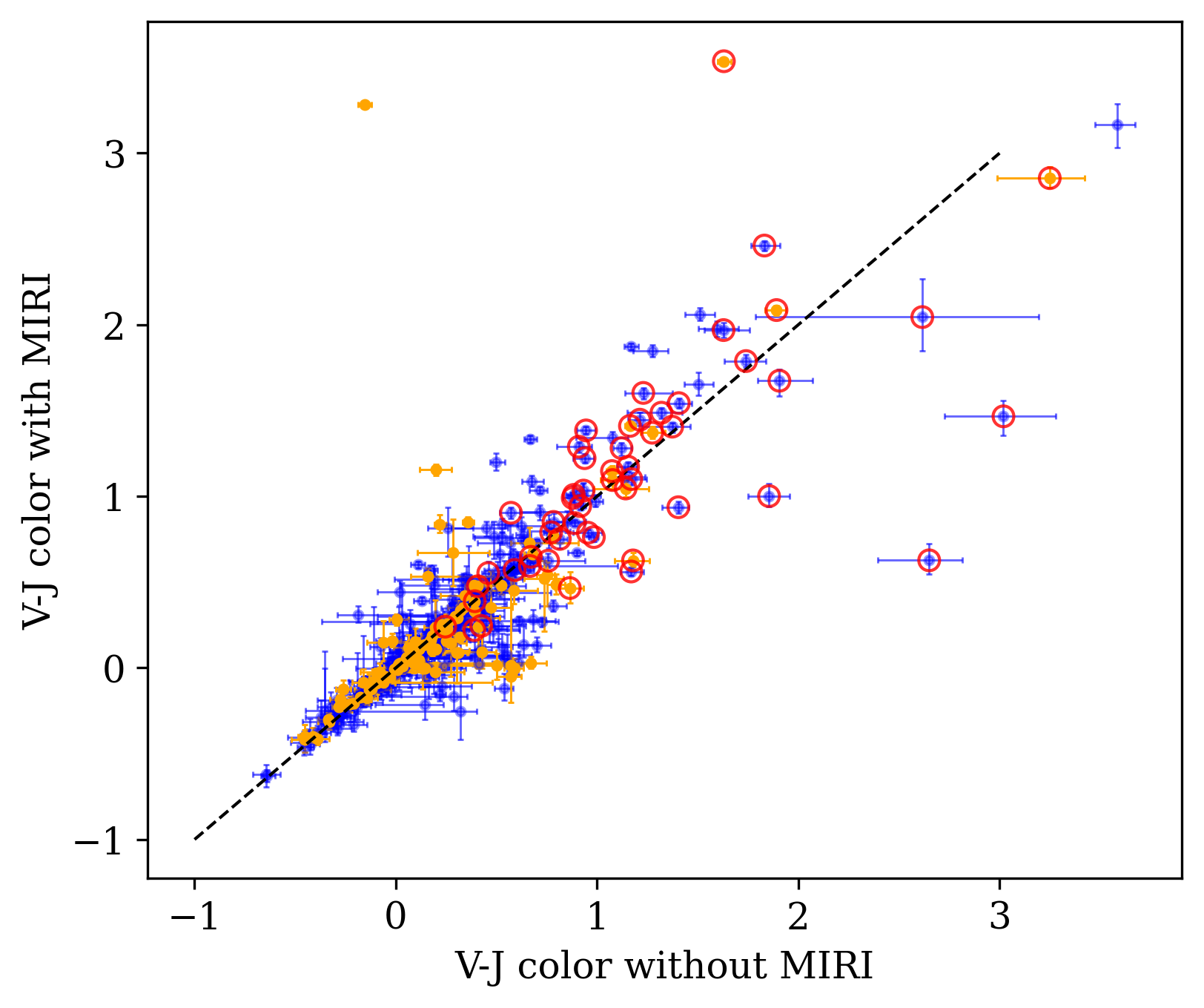}
  \vspace{-2ex}
  \caption{In this plot, we compare output SPS properties of galaxies for wMIRI (y-axis) and w/oMIRI (x-axis) cases. We compare stellar masses and SFR in the left and right panels of the first row, respectively, sSFR (left) and $A_{V}$ (right) in the second row, and rest-frame $U-V$ (left) and $V-J$ (right) colors in the third row. Galaxies with available spectroscopic redshifts are plotted as orange points, and galaxies with photometric redshifts are plotted as blue points. The red encircled points in the plots highlight the massive galaxies with ($\log_{10}(M_\star / M_\odot) > 10$) and the black dotted line shows the 1:1 line.}
  \label{fig:compare}
\end{figure*}

In Fig.~\ref{fig:compare} we compare the stellar masses obtained by including and excluding the MIRI  photometry; we find that the stellar masses are similar with little scatter (standard deviation of 0.12), which is typical for SED modeling (up to $\sim0.3$ dex) \citep{Mobasher_2015}. However, at the higher stellar mass range, we see a small deviation where wMIRI-derived stellar masses are systematically lower than the masses derived w/oMIRI. We plot the differences (Fig.~\ref{fig:mass_diff}) in the logarithm of stellar masses derived wMIRI and w/oMIRI and find that the typical value of the differences is near zero for the majority of the galaxies with reasonable scatter. However, for 2 objects the difference (wMIRI stellar masses - w/oMIRI stellar masses) may go even lower than -0.5 dex, and both of them are very massive galaxies with their w/oMIRI stellar masses of ($\log_{10}(M_\star / M_\odot) \gtrapprox 10.5$). There exists only one object with such a large positive deviation (i.e., where the wMIRI stellar mass is larger than the w/oMIRI derived stellar mass) but is a very low-mass galaxy of ($\log_{10}(M_\star / M_\odot) \sim 9$) for which the stellar mass increases to ($\log_{10}(M_\star / M_\odot) \sim 9.65$) with the addition of MIRI photometry. We also find that for the wMIRI case, the output posteriors for stellar masses become narrower, with the difference between their 84th and 16th percentiles ($1\sigma$ posterior width) decreasing by $\sim0.02$ dex. To compare our results with Figure 15 in \citet{Duan_2026}, we plot the median differences in stellar masses of galaxies in log stellar mass bins of $\Delta \log(M_\star/M_\odot) = 1$ in Fig.~\ref{fig:median_mass}. The median mass difference for the complete range of stellar masses is $0.010^{+0.097}_{-0.102}$ dex, which is similar to the median difference calculated by \citet{Duan_2026} of $0.008^{+0.139}_{-0.147}$ dex.

We examine the differences in the derived stellar mass (wMIRI- w/oMIRI) with respect to the galaxy redshifts and find that there is no systematic trend with redshift for the deviation of stellar masses with positive and negative scatter (see right panel of Fig~\ref{fig:mass_diff}). There are 3 galaxies at redshifts of $z\gtrapprox8.5$ that show systematically reduced stellar masses with the addition of MIRI photometry. This suggests that stellar mass estimates at very high redshifts may be overestimated in the absence of MIRI photometry. However, the number of galaxies is too small to reach a firm conclusion. Our results are also consistent with the results of \citet{Duan_2026}. We have binned the galaxies into redshift bins of 1 and plotted the median difference in log stellar mass (wMIRI - w/oMIRI) in each bin as a function of redshift. The median mass difference tends to be negative (lower masses for the wMIRI case) beyond the redshift of $z\sim5$ for all massive galaxies with w/oMIRI stellar masses of $\log(M_\star/M_\odot) > 10$ (see Fig~\ref{fig:median_z} in appendix~\ref{appendix:appendix}).

\subsubsection{Star formation properties}\label{subsec:comparison}
We compare the SFR measurements obtained with and without MIRI in the top right panel of Fig~\ref{fig:compare}; a similar comparison, but now for the sSFR is shown in the left panel of the second row of that figure. In contrast to the stellar masses, we find that the effect of MIRI photometry is far stronger on other derived star formation properties of galaxies via SED modeling. The comparison of wMIRI and w/oMIRI SFRs shows similar values with reasonable scatter; however, several outlier galaxies exhibit large scatter, and their wMIRI SFRs are as low as 3 dex below the w/oMIRI values. For the outlier galaxies, the SFR is systematically reduced with the addition of MIRI photometry.

The reduction in SFR for wMIRI SED modeling occurs for a variety of galaxies spanning a wide range of SFRs. We also see that all galaxies with highly reduced SFR (by 2-3 dex) are massive ($\log_{10}(M_\star / M_\odot) > 10$) galaxies. Similarly, the plot comparing the wMIRI and w/oMIRI sSFR of the galaxies also shows systematically reduced sSFR, with massive galaxies ($\log_{10}(M_\star / M_\odot) > 10$) showing the largest deviations (see left panel of second row in Fig~\ref{fig:compare}). By comparing sSFRs, we find that with the inclusion of MIRI photometry, several star-forming galaxies with log(sSFR$/yr^{-1}$) greater than $-9$ also turn out to be completely quiescent, with their $\log$(sSFR$/yr^{-1}$) reaching even lower values than $\log$(sSFR) of $-11$ as per the criterion used by \citet{Hartley_2023} to select quiescent galaxies in TNG300 simulations. This indicates the presence of massive and quiescent galaxies in the early universe. 

\begin{figure*}
  \centering
  \includegraphics[width=0.999\textwidth]{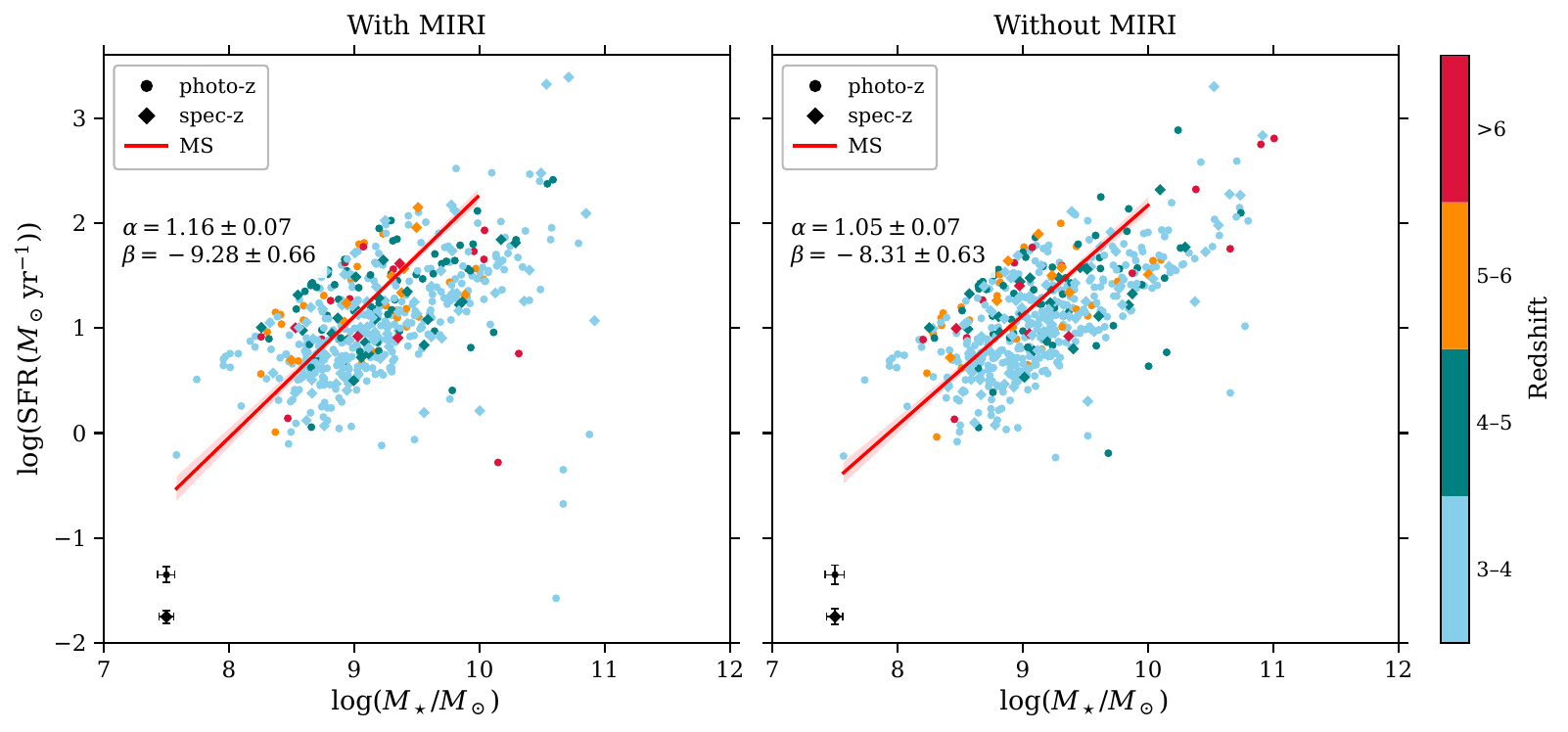}
  \caption{The left and right panels show the SFR vs mass distribution for our w/oMIRI and wMIRI outputs, respectively. The galaxies with available spectroscopic redshifts are plotted as diamonds, while galaxies with photometric redshifts are plotted as dots. The black diamond and dot points in the lower left corner of the plot show the median uncertainties on stellar mass and SFR for our sample. The red line corresponds to the fitted galaxy main sequence line (MS), and the red shaded region shows the uncertainty on the fitted line. $\alpha$ is the slope and $\beta$ is the intercept of the fitted lines. By adding MIRI photometry, we find that several galaxies lying on the galaxy MS using only HST+NIRCam photometry get displaced to the locus of quiescent galaxies (more than 1 dex below the MS \citep{Sherman_2020, Fang_2018}) once MIRI photometry is included. The color map and the color bar on the right indicate the redshifts of the galaxies in the redshift bins of 3-4, 4-5, 5-6 and $z>6$.}
  \label{fig:MS}
\end{figure*}

\begin{figure*}
  \centering
  \includegraphics[width=0.45\textwidth]{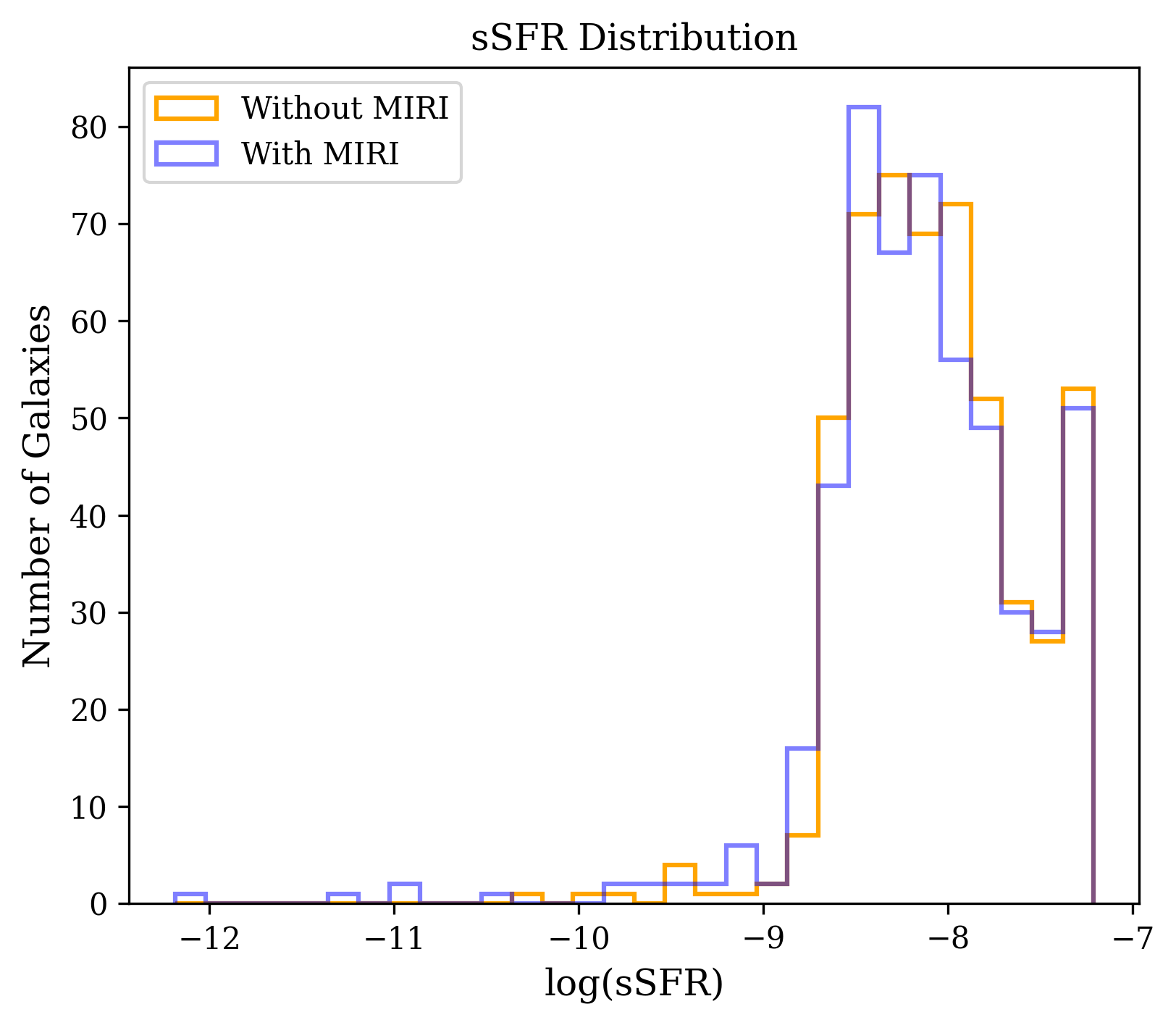}
  \includegraphics[width=0.45\textwidth]{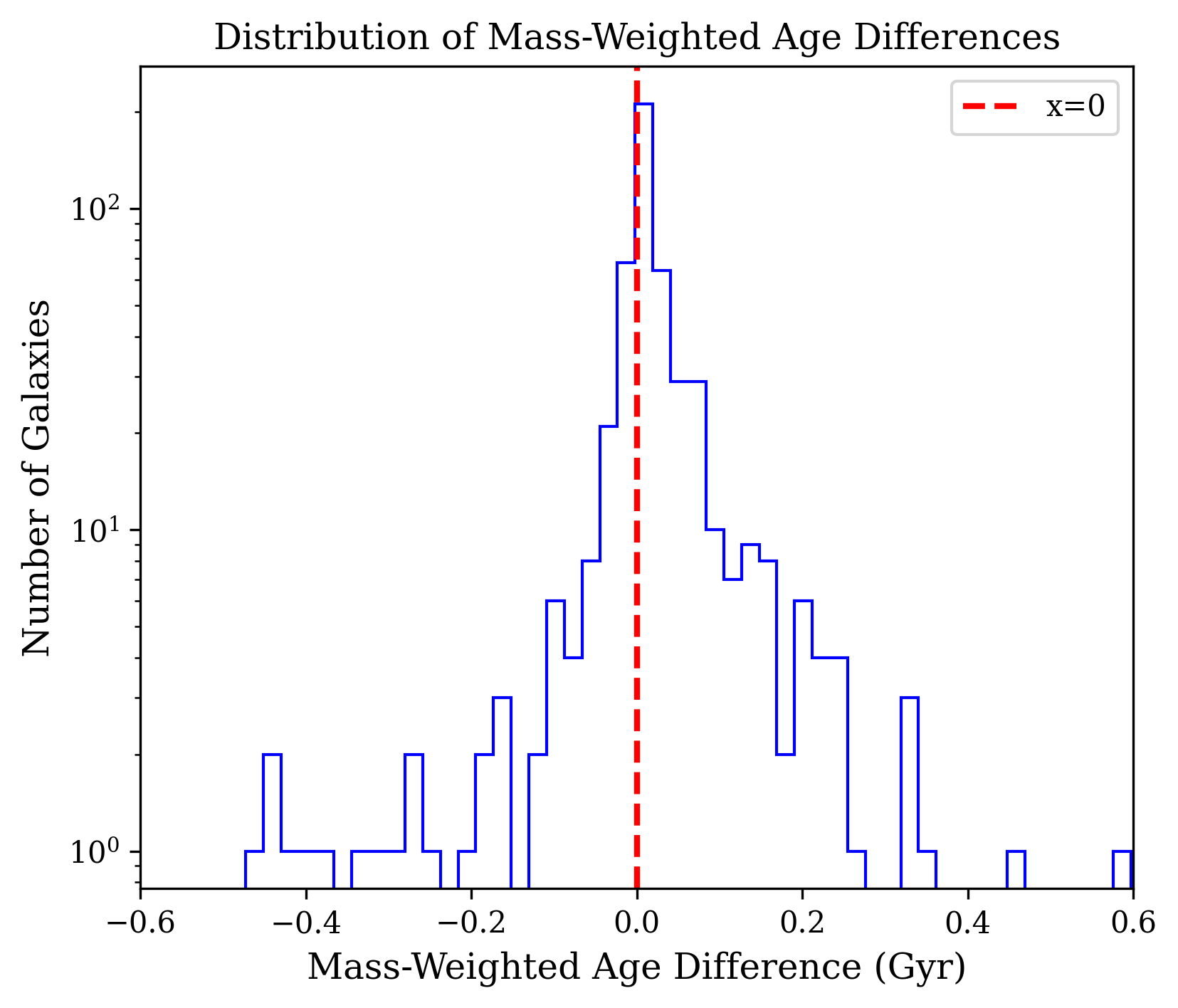}  
  \caption{The left panel shows the histogram of the log(sSFR) for all galaxies in our sample in blue and orange for wMIRI and w/oMIRI SED modeling. The right panel shows the difference (wMIRI - w/oMIRI) of the mass-weighted age (MWA) of the galaxies in our sample for SED modeling for the wMIRI and w/oMIRI cases, and the vertical red line corresponds to zero difference or wMIRI - w/oMIRI = 0.}
  \label{fig:hist}
\end{figure*}

\subsubsection{Dust content, age, and rest-frame colors}
In our BAGPIPES SED modeling, we have used the Calzetti law \citep{Calzetti_2000} to determine the dust properties of galaxies. From the Calzetti law, we derive the absolute magnitude attenuation in the V-band (rest-frame 5500 $\mathrm{\AA}$), termed $A_{V}$, as an indicator of the dust content in the galaxy. The dust absorption is most significant in the UV, and higher values of $A_{V}$ (higher attenuation) are associated with higher dust content in galaxies. $A_{V}$ is calculated using energy balance equations, assuming that the amount of light absorbed in the rest-frame UV is re-emitted in IR bands. We compare the $A_{V}$ values from our wMIRI and w/oMIRI outputs and find a systematic and significant decline in $A_{V}$ values. For a few galaxies, $A_{V}$ decreases by more than 3 magnitudes, all of which are massive galaxies with stellar masses of $\log_{10}(M_\star / M_\odot) > 10$. When comparing the derived mass-weighted ages of galaxies, we find that the majority turn out to be systematically older when using MIRI data (see Fig~\ref{fig:hist}), plausibly due to early onset of star formation in wMIRI SFHs. We have plotted the histogram of the difference in mass-weighted age (MWA) for wMIRI and w/oMIRI cases, which shows a clear higher density of galaxies with increasing MWA. MIRI helps breaking the age-dust degeneracy in the SED modeling, as MIRI covers the rest-frame J band at redshifts $z>3$ (see section~\ref{sec:detailed_comparison} for further discussion). This leads to more robust estimates of the rest-frame colors (U-V and V-J) derived from SED modeling. From Fig~\ref{fig:compare}, we see the rest-frame UV colors are not much affected by adding MIRI data to the SED modeling, except for a small subsample of galaxies for which the derived rest-frame U-V colors decrease systematically, with all of the outlier galaxies being massive. For V-J colors, we see significant scatter while comparing wMIRI and w/oMIRI outputs, with a large population of galaxies showing redder V-J colors in the wMIRI case. This is evident as NIRCam filters alone are not sufficient to constrain the galaxy SED in rest-frame J band at these redshifts. Galaxies with high stellar masses tend to be much bluer in V-J color due to their lower star formation/quiescent nature and stellar population being better modeled.
\label{subsec:comparison}

\subsection{The galaxy main sequence}
In the nearby universe, star-forming galaxies show a tight correlation between their stellar masses and SFRs, also known as the galaxy main sequence (MS) \citep{Noeske_2007, Daddi_2007, Elbaz_2007}. We plot the logarithm of SFR with respect to the logarithm of stellar mass (for galaxies with $\log_{10}(M_\star / M_\odot) \lesssim 10$) to check the position of our high-redshift ($3<z<8$) sample on the galaxy MS (Fig. ~\ref{fig:MS}). We fit a linear MS to our sample using least squares to account for asymmetric errors in stellar mass and SFR, and remove quiescent galaxies from the fit, as they may bias the fitted MS. We use the selection criterion for quiescent galaxies with sSFR $({yr}^{-1}) < 0.2/t_{H}(z)$, where $t_{H}(z)$ is the age of the universe at the observed redshift of a galaxy. This criterion for quiescence has been used by previous works analyzing high-redshift quenched galaxies \citep[e.g.,][]{Carnall_2023a, Carnall_2023b, Looser_2024, Baker2025oct, Yang_2026, Prasal2026}. We find that the slope and y-intercept of the galaxy MS are similar within 1$\sigma$ uncertainties for both wMIRI and w/oMIRI cases, and the scatter around the MS is larger for the wMIRI case. The most striking difference that we see is the increase in the number of massive and quiescent galaxies (several galaxies towards the lower right of the fitted MS) for the wMIRI case that are barely present in the case of the w/oMIRI MS plot (Fig~\ref{fig:MS}). For the wMIRI case, although the majority of galaxies are still in the main-sequence, several lie below the MS, indicating the existence of quiescent galaxies at high redshifts $3 < z < 8$. This is consistent with the trends we have found of decreasing SFR and sSFR with the addition of MIRI photometry (see section~\ref{subsec:comparison}). This becomes much clearer in our histograms of specific star formation rates (sSFR) of these galaxies, where we see a small population of extremely quiescent galaxies with log sSFR$/yr^{-1}$ $\lesssim-11$ in the case of SED modeling with HST/NIRCam + MIRI photometry \citep{Bluck_2024}.

\subsection{The rest-frame UVJ diagram}
\begin{figure*}
  \centering
  \includegraphics[width=0.495\textwidth]{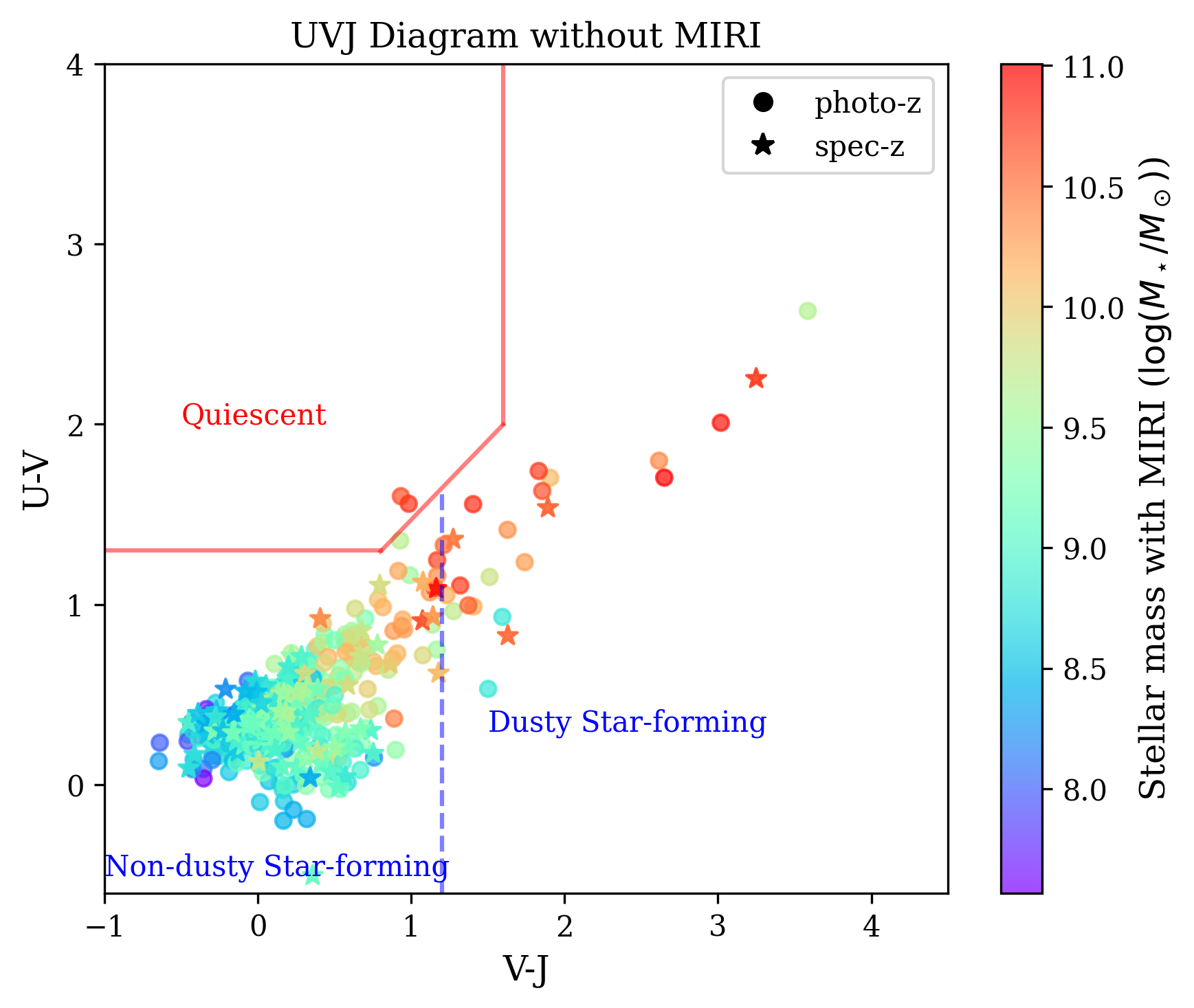}
  \includegraphics[width=0.495\textwidth]{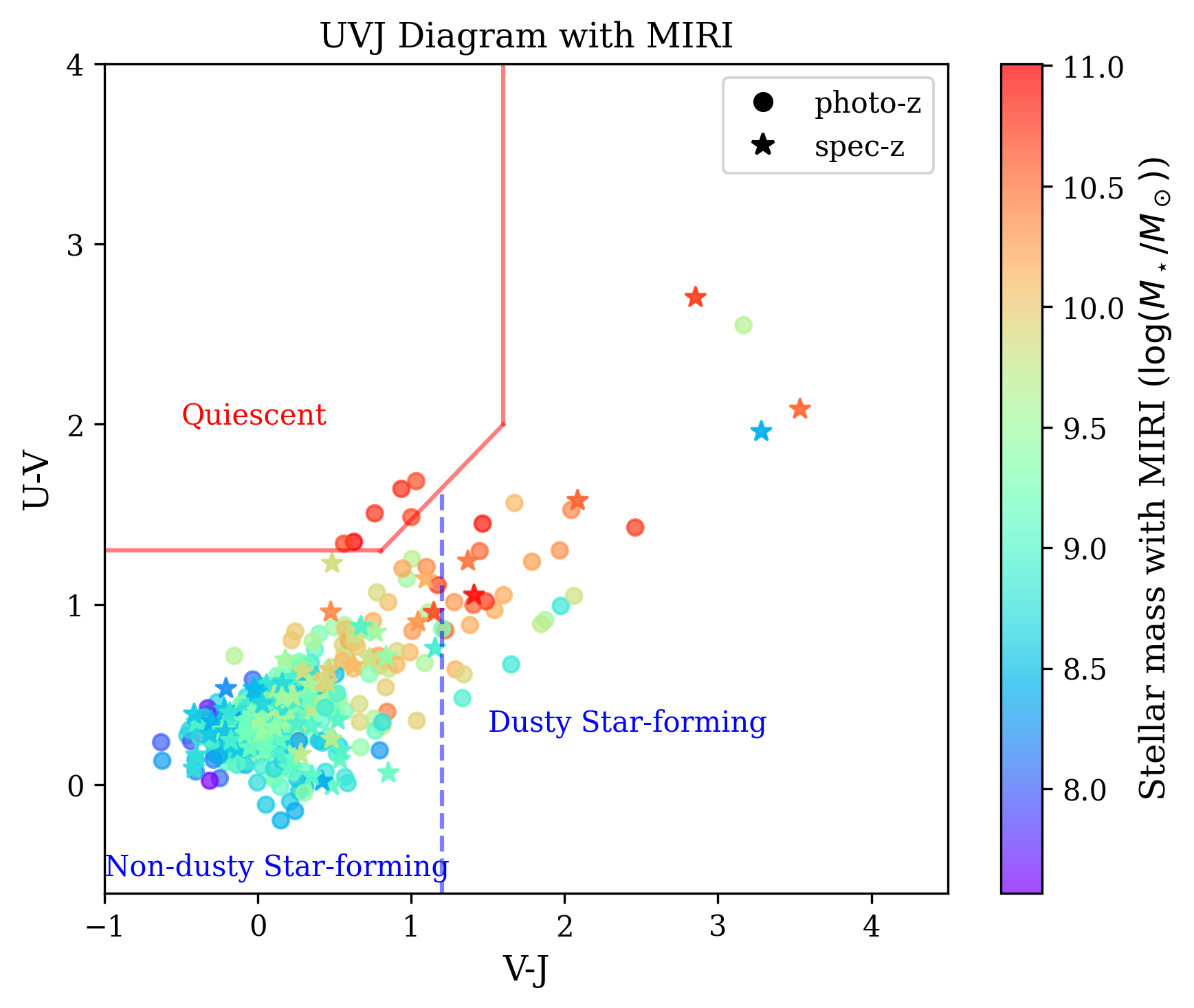}
  \caption{The left and right panels show the galaxies plotted on the UVJ color-color diagram for w/oMIRI and wMIRI cases, respectively. We have plotted V-J and U-V colors on the horizontal and  vertical axes, respectively. The red wedges separating the quiescent galaxies from the rest of the sample have been taken from \citet{RJ_Williams_2009, Whitaker_2011}, and the blue line separating the dusty and non-dusty star-forming galaxies has been taken from \citet{Spitler_2014}. The galaxies with and without spectroscopic redshifts are plotted as star and dot markers, respectively. The color bar shows the stellar masses of galaxies, with red points being the most massive galaxies.}
  \label{fig:UVJ}
\end{figure*}

We show the derived UVJ color-color diagrams for both wMIRI and w/oMIRI cases in Fig.~\ref{fig:UVJ}. This diagram has been widely used to identify star-forming and quiescent galaxies, as well as dusty and non-dusty galaxies based on their rest-frame colors \citep{Spitler_2014, Whitaker_2011, RJ_Williams_2009}. One of the striking differences in the rest-frame UVJ diagram in the wMIRI case, as compared to the w/oMIRI case, is the presence of a population of quiescent galaxies. We see that several galaxies transition from the dusty, star-forming regime to the quiescent, non-dusty regime. Furthermore, we also find that in the w/oMIRI plot, several massive galaxies lie in the dusty star-forming regime spanning a large range of rest-frame V-J colors. However, dusty star-forming galaxies become more clustered towards lower V-J color values in our wMIRI rest-frame UVJ diagram. This suggests these galaxies are not highly star-forming, and thus require smaller dust content to absorb their rest-frame UV fluxes. This is consistent with our previous results that adding MIRI photometry enables us to detect red quiescent galaxies that are otherwise modeled as being red because of the large estimated dust content,  caused by the limited wavelength range when only NIRCam filters, probing the rest-frame visible, are used. This indicates MIRI's capability of breaking the SFR-dust degeneracy because it is able to probe the longer wavelengths that help in deriving accurate colors. However, an important point to note is that not all galaxies move systematically towards quiescence; some galaxies move from a non-dusty star-forming regime to a dusty star-forming regime, once MIRI photometry is included.

\begin{figure}
  \centering
  \includegraphics[width=0.48\textwidth]{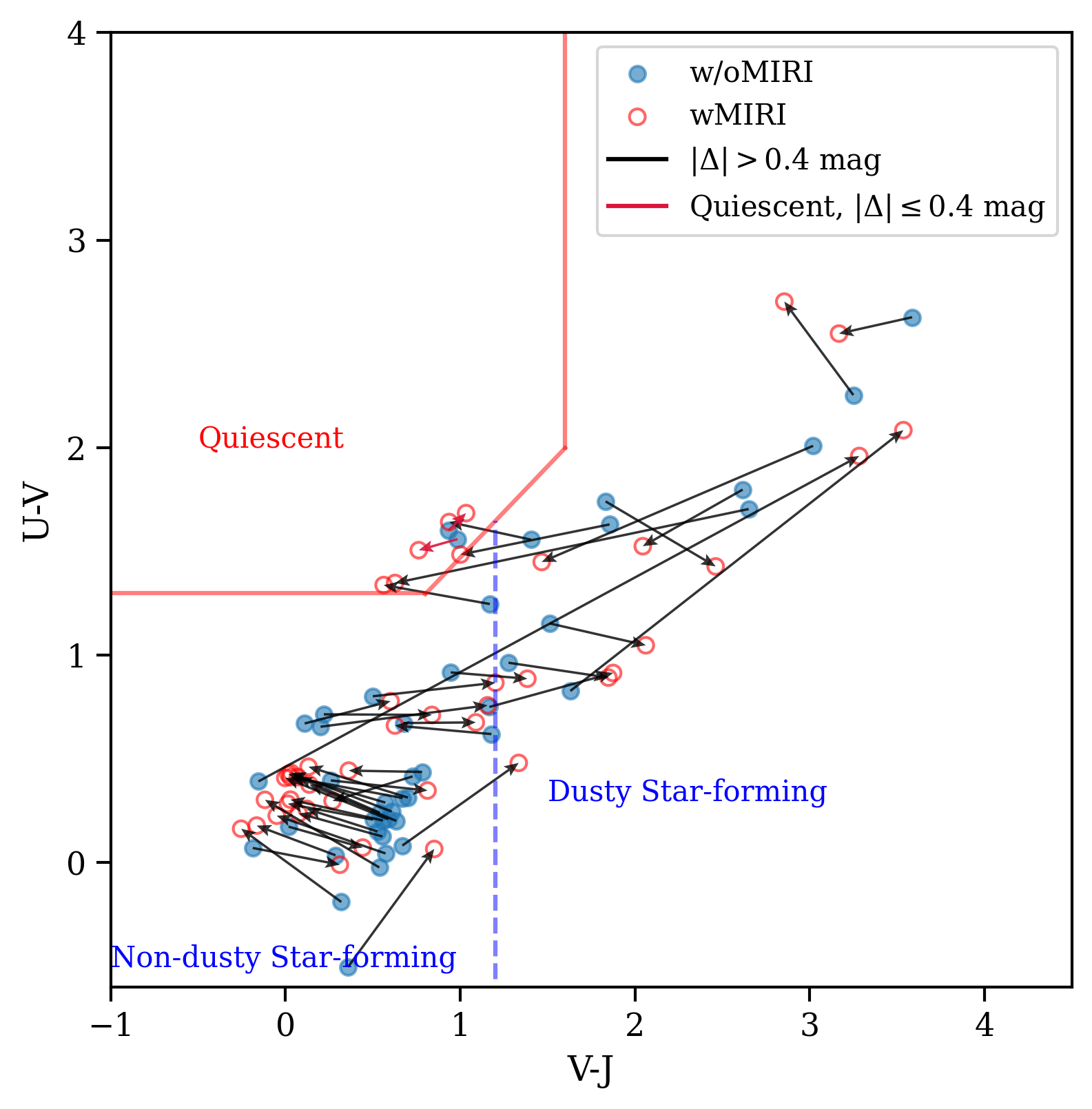}
  \caption{This figure shows how the galaxies move on the UVJ diagram when we add the MIRI photometry in SED modeling. We only show the galaxies for which either of the U-V or V-J colors vary by more than 0.4 magnitude. We have plotted V-J and U-V colors on the x and y-axes and diagnostic lines for separating galaxies into different populations of quiescent, dusty and non-dusty star-forming galaxies, same as Fig. ~\ref{fig:UVJ}. Blue solid circles and red open circles show the location of the galaxies on the UVJ diagram for the w/oMIRI and wMIRI cases, respectively, and the black arrows connecting them show how the galaxies move on the UVJ diagram when we add MIRI photometry in the SED modeling. We also show the movement of the two quiescent galaxies that were identified as quiescent even in w/o MIRI UVJ diagram using crimson arrows; the U-V and V-J colors do not change within $<0.2$ mag for these 2 objects. Few dusty star-forming galaxies transition into non-dusty star-forming and vice-versa, and several galaxies systematically shift towards the quiescent region.}
  \label{fig:arrow}
\end{figure}

\section{Discussion}

\label{sec:Discussion}
\subsection{SED modeling and choice of priors}
For our wMIRI and w/oMIRI BAGPIPES runs, we provide the same photometric redshifts derived with EAZY, including MIRI data, and, when available, spectroscopic redshifts from JADES DR4 as priors. Photometric redshifts derived via EAZY are remarkably similar whether or not MIRI data are included, which is expected, as the photometric redshift should not be biased by the addition of longer-wavelength filters, given that we already have multiple medium-band filters that provide robust results for photometric redshifts. EAZY uses a frequentist approach to estimate photometric redshifts by fitting a linear combination of SED templates for a grid of photometric redshifts to the observed galaxy SED, providing accurate photometric redshifts. However, because of the frequentist approach in EAZY, the SPS parameter space is not explored thoroughly, so the SPS properties may not be self-consistent and not reliable for the calculation of other galaxy properties. Unlike EAZY, BAGPIPES uses Bayesian inference to generate reliable joint posteriors on the output SPS parameters by exploring a vast parameter space of galaxy properties. 

\subsection{Systematic effect of MIRI photometry on galaxy properties derived from SED fits}
\label{sec:detailed_comparison}
\begin{figure*}
  \centering
  \includegraphics[width=0.6\textwidth]{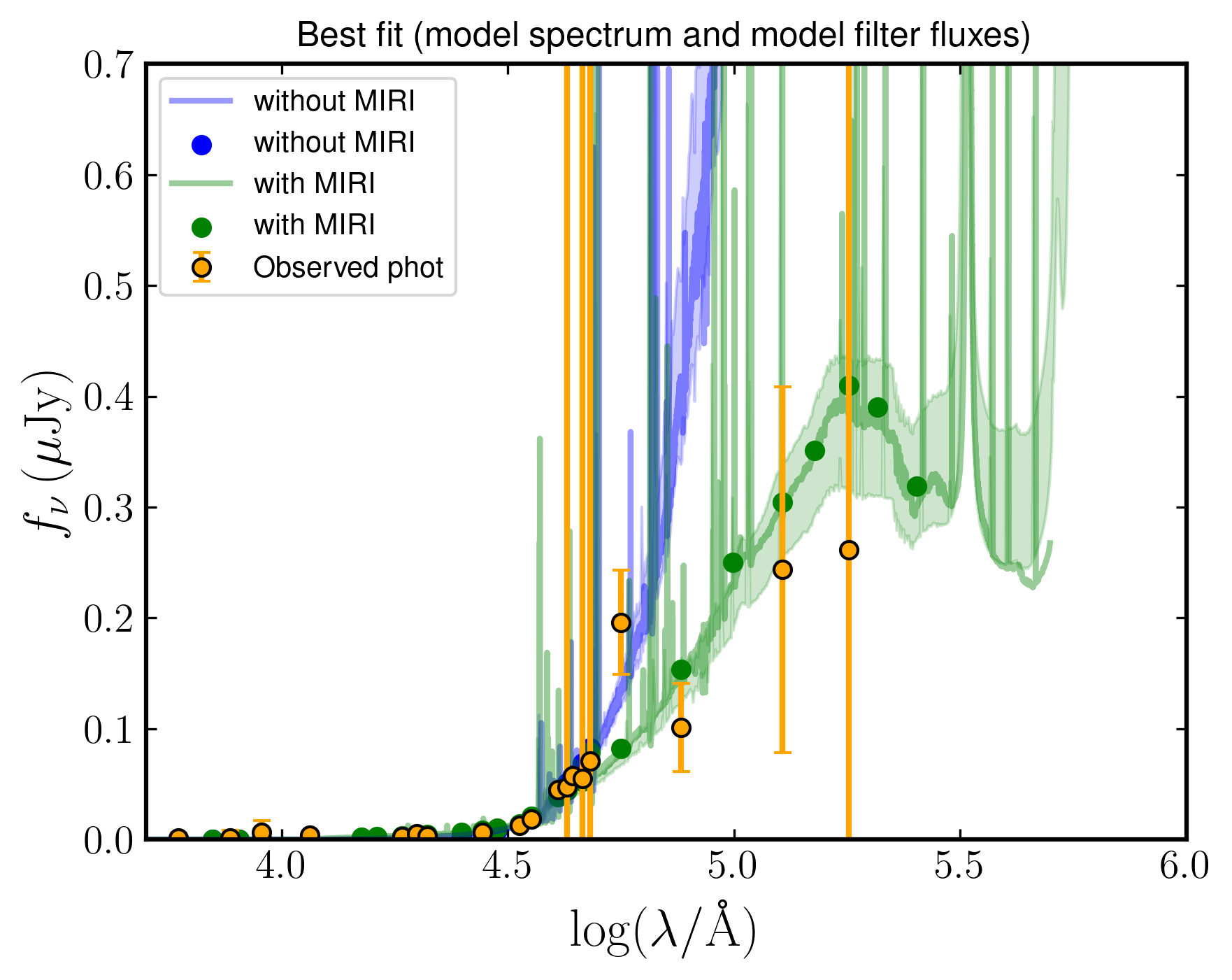}
  \caption{This figure shows the BAGPIPES output SED models of object with JADES DR5 ID of 90354 that shows $\sim1$ dex reduction in stellar mass when including MIRI photometry. The green and blue curves show the modeled SEDs for the wMIRI and w/oMIRI cases, respectively, and the shaded region shows the 16th to 84th percentile range of the fitted SED for each case. The orange points encircled in black show the observed fluxes in different filters, while green and blue points show the model fluxes in these filters as derived by BAGPIPES for wMIRI and w/oMIRI cases. We caution the reader that this object has been identified as a candidate LRD without spectroscopic data by \citet{Williams_2024}.}
  \label{fig:90354}
\end{figure*}

As discussed in section ~\ref{subsec:mass_comparison}, we find that, in most cases, the stellar mass estimates of the galaxies are not much affected by the inclusion of MIRI photometry in the SED modeling except for massive galaxies ($\log_{10}(M_\star / M_\odot) > 10$). The earlier studies that relied only on NIRCam broad-band imaging, derived  stellar masses that are over-estimated in the absence of MIRI data \citep{Papovich_2023, Tao_Wang_2025}. However, it has been suggested that the dense coverage of medium- and broad-band filters of NIRCam is sufficient to derive accurate stellar masses without relying on the longer-wavelength photometry from MIRI \citep{Helton_2025}. Stellar mass is an integrated quantity and hence heavily dependent on the correct estimation of the continuum in the galaxy SEDs. Strong emission lines may contaminate the flux in broad-band filters, causing incorrect estimates of the continuum flux and, subsequently, other derived SPS properties \citep{Helton_2025, Suess_2024}. Medium bands are more sensitive to the presence of emission lines because their narrower wavelength range boosts the contrast between the line flux and the continuum, thereby breaking this degeneracy. However, in our study, even in the presence of medium-band photometry (section~\ref{subsec:mass_comparison}), we see a minimal trend of reduced stellar masses when using MIRI photometry for the most massive population of galaxies. This is also clear from our plot of the differences in the logarithm of stellar masses (wMIRI - w/oMIRI) with respect to the w/oMIRI stellar masses (Fig~\ref{fig:mass_diff}). Previous work by \citet{Tao_Wang_2025} has pointed out that the differences in the derived stellar mass are more profound at high redshifts of $z\gtrapprox5$. We do not see such trends at $z\lesssim7$, and beyond this redshift our numbers are too small to be conclusive (sec~\ref{subsec:mass_comparison}). For the wMIRI case, the derived stellar mass decreases by more than $\sim1$ dex in the case of two galaxies (JADES DR5 IDs: 90354 and 132229). However, we caution the reader that both objects were identified as candidate little red dots (LRDs) using color-color selection criteria by \citet{Williams_2024, Gonzalez_2024} and that we have not included any AGN contribution in our SED modeling with BAGPIPES. However, \citet{Gonzalez_2024} argue that the object with JADES DR5 ID of 132229 has also been identified to be a Quasi-hostless LRD by \citet{Witten_2026}. For galaxy JADES-90354 we compare the model SEDs as derived by BAGPIPES in the wMIRI and w/oMIRI cases to understand the large discrepancy in stellar masses in (Fig~\ref{fig:90354}). We see in the absence of MIRI filters, our sampling assigns greater weight to models predicting high NIR fluxes. We note that the observed MIRI photometry presents flux values much lower values than those predicted  by the w/oMIRI models. Consequently, adding MIRI photometry systematically reduces the model fluxes to match the observed fluxes in the MIRI filters, decreasing the brightness of the galaxy and resulting in reduced stellar mass \citep{Gonzalez_2024}. We have listed the derived wMIRI and w/oMIRI properties of these 2 objects in the table ~\ref{Tab:outliers}.

Other derived SPS properties, such as SFR, sSFR, dust content, age, and rest-frame colors, show systematic interconnected changes when MIRI photometry is included. The changes in star formation properties are more profound compared to the stellar masses, as several star-forming galaxies lying on the galaxy main sequence (MS) when no MIRI data are considered get moved into the quiescent galaxy locus when MIRI photometry is added to model their star formation histories (SFHs) (Fig~\ref{fig:MS}). We see that the sSFR decreases drastically for massive galaxies with the addition of MIRI photometry, indicating the presence of a population of massive, quiescent galaxies. We find that $A_{V}$ (thus dust content) decreases and the stellar population in galaxies becomes older, with a systematic increase in the galaxies' mass-weighted age (MWA) (see Fig~\ref{fig:hist}) with the addition of MIRI photometry. This is also consistent with a minimal trend of decreasing (bluer) U-V colors, which is consistent with the fact that NIRCam alone is able to probe rest-frame U and V bands at these redshifts. The massive quiescent galaxies show redder U-V colors as they are not intensely forming new stars. Since MIRI allows us to probe the rest-frame J-band at these high redshifts, the derived V-J colors are more reliable for the wMIRI case than those from NIRCam photometry alone because of the lack of observational constraints in the rest-frame NIR. Derived V-J colors are more affected, show a large scatter, and decrease systematically by more than 2 magnitudes for some massive galaxies for wMIRI case. Accurate V-J colors provide an accurate slope of the galaxy SED in the NIR, providing correct estimates of the older stellar population with a consistent systematic increase in the MWA of the galaxies (see Fig~\ref{fig:hist}). We find systematically lower SFRs that are averaged over the last 10 Myr, implying that O \& B-type stars that dominate the UV flux are fewer in number, and thus less dust content is also sufficient for their UV fluxes to be absorbed. This causes a lower estimation of dust content and is consistent with our systematically decreased $A_{V}$ values. In short, MIRI photometry leads to breaking the age-dust degeneracy by measuring accurate V-J colors and providing more weight to galaxy model SEDs with lower star formation rates. Observed measurements of U-V and V-J colors provide accurate estimates of galaxy stellar populations and ultimately the dust content. The impact of MIRI photometry on the derived properties is most profound for massive galaxies. For a large population of massive galaxies, the SFR, sSFR, and $A_{V}$ all decrease by several dex, while the stellar masses are relatively unchanged and MWA is systematically increased. For MWA, we see that a few massive galaxies also turn out to be younger, while overall, there is an increase in the MWA of the galaxies (352 out of a total of 518 in our sample) when using MIRI data. We also find that for 278 galaxies the sSFR decreases, MWA increases, and $A_{V}$ decreases simultaneously, supporting our discussion of how the systematic changes in the derived SPS properties are interconnected. 

\subsubsection{Movement of galaxies on the rest-frame UVJ color-color diagram}
In the rest-frame UVJ diagram, we observe the emergence of several quiescent galaxies (total of 6) using MIRI photometry, of which only 2 would be classified as quiescent in the w/oMIRI case (Fig ~\ref{fig:UVJ}). We also investigate how these galaxies move on the UVJ diagram when adding MIRI photometry in the SED modeling (Fig ~\ref{fig:arrow}). Although there are no strong trends present in the movement of galaxies on the rest-frame UVJ diagram, we see that by adding MIRI photometry in the SED modeling a few galaxies previously classified as non-dusty galaxies move into the dusty star-forming regime. Dusty star-forming galaxies also show a weak trend of moving towards the quiescent region when including MIRI data. We also notice that 2 quiescent galaxy candidates predicted from the w/oMIRI SED modeling still lie in the quiescent region of the UVJ diagram for the wMIRI case. This shows the improved capability of identifying quiescent galaxies using the rest-frame UVJ color-color diagram for the wMIRI case. All of the quiescent galaxies, as predicted by their derived sSFR using the criterion of wMIRI sSFR $({yr}^{-1}) < 0.2/t_{H}(z)$ (total of 5), are present in the quiescent regime of the UVJ diagram for the wMIRI case. This is due to the accurate rest-frame colors derived using observed MIRI photometry in the SED modeling. The UVJ diagram shows one more candidate quiescent galaxy that does not satisfy the sSFR criterion used for quiescence. 


\subsection{High-z massive quiescent galaxy candidates}

Adding MIRI photometry uncovers a population of quiescent galaxies  (QGCs), as evidenced by several indicators of quiescence such as the rest-frame UVJ diagram, sSFR, and their location below the galaxy star-forming main sequence. We have listed these quiescent galaxies in Table~\ref{Tab:outliers}. Out of the 6 QGCs identified in the wMIRI rest-frame UVJ diagram, 5 also satisfy the criterion for quiescence based on sSFR ($\mathrm{sSFR}\,(\mathrm{yr}^{-1}) < 0.2/t_{H}(z)$), except for one galaxy, JADES-121710. However, quiescent selection based on the rest-frame UVJ diagram at these redshifts ($z>3$) may be contaminated by little red dots (LRDs). Both JADES-121710 and JADES-132229 have been identified as LRD candidates using color selection \citep{Gonzalez_2024, Williams_2024}. JADES-132229 is also included in the LRD sample of \citet{Witten_2026} based on NIRSpec/PRISM data, which suggests that its SPS properties, including SFR and sSFR, may be biased, as we have only used stellar templates in our SED modeling. JADES-121710 does not yet have a spectrum. If it is spectroscopically confirmed as an LRD in future studies, it would further show how LRDs may contaminate the UVJ color-color selection of quiescent galaxies.

The remaining 4 galaxies, JADES-173459, JADES-174451, JADES-214075 and JADES-214953, satisfy both the UVJ and sSFR criteria and remain robust quiescent candidates at $z\approx3.4$--$3.7$. Their wMIRI SFHs show that, when MIRI photometry is included, the models suggest these galaxies assembled their stellar masses within $\lesssim300-400$ Myr and became quenched by epoch of their observed redshifts. (Fig~\ref{fig:sfh_214075_173459}). The rest-frame UVJ color-color diagram identifies JADES-174451 and JADES-214953 as quiescent galaxies even for the w/oMIRI case, but JADES-214953 does not satisfy the sSFR criterion for quiescence without using MIRI data. This is consistent with results of \citet{Antwi-Danso_2023}, who show that the rest-frame UVJ color selection criterion may not reliably identify the population of quiescent galaxies at high redshifts of $z\gtrsim3$ when only NIRCam data are used, as also suggested by other works \citep{Baker2025may, Baker2025oct}.

It is important to understand the mechanisms that enabled such massive galaxies to become quenched at such high redshifts. It is not clear whether these galaxies have already depleted their gas reservoirs or whether their star formation has paused temporarily and may be reignited in the future \citep{Looser_2025}. However, the study by \citet{Looser_2025} is limited to low-mass galaxies and may not explain our high-redshift massive quiescent galaxy population. Spectroscopic observations of such galaxies will help constrain their metallicity and chemical composition, providing improved constraints on their SFHs. In the future, ALMA observations may provide direct measurements of the cold gas content of these galaxies. It will be interesting to know what sort of star formation history and baryon-to-star conversion efficiency are required if these galaxies have really exhausted their gas content at such an early epoch in the Universe.

\section{Summary and future aspects}
\label{sec:summary}
We have analyzed the effect of including rest-frame mid-infrared photometry for galaxies between $3\leq z \leq8$ on the derived galaxy properties by SED modeling. We have used photometry in NIRCam and MIRI filters from the publicly available JADES DR5 and SMILES DR1 catalogs. We have used BAGPIPES to derive model SEDs of SMILES sources with counterparts in the JADES catalog, including and excluding the MIRI photometry as provided in the SMILES catalog. Comparing our outputs for wMIRI and w/oMIRI BAGPIPES runs, we find that stellar masses derived from the SED modeling are not much affected by the addition of MIRI photometry, with the exception of a few massive galaxies. Interestingly, other derived properties are systematically affected in interconnected ways, such that, on average, galaxies turn out to be older, less star-forming, and less dusty when the MIRI data are included. This happens because MIRI is able to break the age-dust degeneracy, allowing model SEDs with older stellar populations and less dust to be assigned more weight in the SED modeling. All such systematic effects are primarily dominant for massive ($\log_{10}(M_\star / M_\odot) \gtrapprox 10$) galaxies. We have also identified a sample of massive quiescent galaxies in the early universe, which typically happens due to short periods of intense star formation followed by rapid quenching. Targeted high-quality spectroscopic studies are required to get a deeper understanding of the star formation and metallicity in these galaxies. More studies are needed to dive into this vast SPS parameter space and investigate how to derive accurate galaxy properties in the early universe with new JWST data. We conclude that when only NIRCam photometry is used for deriving SPS properties of galaxies, care must be taken for massive and/or quiescent galaxies. An important aspect to note is that our results may be affected by small-number statistics, and future studies with larger samples of galaxies with uniform JWST observations from NIRCam and MIRI, are needed. Upcoming large surveys, such as MINERVA \citep{Muzzin_2025}, will provide valuable and large datasets for such studies.

\begin{deluxetable*}{lccccccc}
\label{Tab:outliers}
\tablewidth{0pt}
\tabletypesize{\small}
\tablecaption{SPS properties of outliers \label{tab:description}}
\tablehead{
\colhead{} &
\colhead{\textbf{log($M_\star/M_\odot$)}} & 
\colhead{\textbf{log(SFR ($M_\odot\,\mathrm{yr}^{-1}$)})} & 
\colhead{\textbf{log(sSFR ($yr^{-1}$))}} & 
\colhead{\textbf{$A_V$}} & 
\colhead{\textbf{MWA (Gyr)}} & 
\colhead{\textbf{U-V$_{\rm rest}$}} & 
\colhead{\textbf{V-J$_{\rm rest}$}}\\
\colhead{} &
\colhead{} &
\colhead{} &
\colhead{} &
\colhead{(mag)} &
\colhead{(Gyr)} &
\colhead{(mag)} &
\colhead{(mag)}
}
\startdata
\multicolumn{8}{c}{{\small JADES DR5 ID: 90354$^{\star}$ \quad\quad SMILES ID: 2271 \quad\quad RA: 53.13381962 \quad\quad Dec: $-$27.82824712 \quad\quad $z_{phot} = 8.93$}} \\
Without MIRI     & 10.90 & 2.75 & -8.18 & 4.15 & 0.14 & 2.01 & 3.02 \\
With MIRI  & 9.96 & 1.73 & -8.25 & 2.57 & 0.16 & 1.45 & 1.47 \\
Difference    & -0.94 & -1.02 & -0.07 & -1.58 & 0.02 & -0.56 & -1.55 \\
\hline
\multicolumn{8}{c}{{\small JADES DR5 ID: 121710$^{\star}$ \quad\quad SMILES ID: 2723 \quad\quad RA: 53.12689405 \quad\quad Dec: $-$27.78615382 \quad\quad $z_{phot} = 7.13$}} \\
Without MIRI     & 10.66 & 1.75 & -8.91 & 2.35 & 0.35 & 1.63 & 1.85 \\
With MIRI  & 10.32 & 0.76 & -9.56 & 1.36 & 0.43 & 1.48 & 1.00 \\
Difference    & -0.34 & -0.99 & -0.65 & -0.99 & 0.08 & -0.15 & -0.85 \\
\hline
\multicolumn{8}{c}{{\small JADES DR5 ID: 132229$^{\star}$ \quad\quad SMILES ID: 2870 \quad\quad RA: 53.2040036 \quad\quad Dec: $-$27.77209636 \quad\quad $z_{phot} = 8.75$}} \\
Without MIRI     & 11.01 & 2.81 & -8.21 & 3.61 & 0.15 & 1.70 & 2.65 \\
With MIRI  & 10.15 & -0.28 & -10.42 & 0.86 & 0.38 & 1.35 & 0.63 \\
Difference    & -0.86 & -3.09 & -2.21 & -2.75 & 0.23 & -0.35 & -2.02 \\
\hline
\multicolumn{8}{c}{{\small JADES DR5 ID: 173459 \quad\quad SMILES ID: 93 \quad\quad RA: 53.11332286 \quad\quad Dec: $-$27.86994803 \quad\quad $z_{phot} = 3.49$}} \\
Without MIRI     & 10.71 & 2.59 & -8.12 & 2.24 & 0.11 & 1.25 & 1.17 \\
With MIRI  & 10.88 & -0.01 & -10.89 & 0.47 & 0.44 & 1.34 & 0.56 \\
Difference    & 0.17 & -2.6 & -2.77 & -1.77 & 0.33 & 0.09 & -0.61 \\
\hline
\multicolumn{8}{c}{{\small JADES DR5 ID: 174451 \quad\quad SMILES ID: 112 \quad\quad RA: 53.13802735 \quad\quad Dec: $-$27.86829369 \quad\quad $z_{phot} = 3.68$}} \\
Without MIRI     & 10.66 & 0.38 & -10.27 & 1.38 & 0.88 & 1.60 & 0.93 \\
With MIRI  & 10.61 & -1.57 & -12.18 & 1.30 & 0.45 & 1.68 & 1.03 \\
Difference    & -0.05 & -1.95 & -1.91 & -0.08 & -0.43 & 0.08 & 0.1 \\
\hline
\multicolumn{8}{c}{{\small JADES DR5 ID: 214075 \quad\quad SMILES ID: 1481 \quad\quad RA: 53.19691018 \quad\quad Dec: $-$27.76052856 \quad\quad $z_{phot} = 3.40$}} \\
Without MIRI     & 10.80 & 2.02 & -8.77 & 2.41 & 0.53 & 1.56 & 1.40 \\
With MIRI  & 10.61 & -0.67 & -11.34 & 0.57 & 0.67 & 1.64 & 0.94 \\
Difference    & -0.19 & -2.69 & -2.57 & -1.84 & 0.14 & 0.08 & -0.46 \\
\hline
\multicolumn{8}{c}{{\small JADES DR5 ID: 214953 \quad\quad SMILES ID: 1525 \quad\quad RA: 53.1812412 \quad\quad Dec: $-$27.7565048 \quad\quad $z_{phot} = 3.42$}} \\
Without MIRI     & 10.77 & 1.01 & -9.76 & 1.47 & 0.81 & 1.56 & 0.98 \\
With MIRI  & 10.67 & -0.35 & -11.02 & 0.88 & 0.76 & 1.51 & 0.76 \\
Difference    & -0.1 & -1.36 & -1.26 & -0.59 & -0.05 & -0.05 & -0.22 \\
\enddata
\tablecomments{This table shows the properties of the outlier objects. For JADES GS-90354 and JADES GS-132229, the derived stellar masses decrease by $\sim1$,dex when MIRI photometry is included. All objects except JADES GS-90354 are QGCs identified in this study using the rest-frame UVJ color selection criterion. All QGCs except for JADES GS-121710 are also quiescent based on sSFR criterion. Each section of the table corresponds to one galaxy and shows its derived SPS properties (stellar mass, SFR, sSFR, $A_{V}$, MWA, and rest-frame U-V and V-J colors) with and without including MIRI photometry in the SED modeling. We have noted the JADES \& SMILES IDs, RA, Dec and their derived photometric redshifts using EAZY and also show deviations in derived SPS properties for each object (wMIRI - w/oMIRI).  For quiescent galaxies we naturally see a reduction in their SFR and sSFR while using MIRI along with reduced $A_{V}$ values showing that the dust content is overestimated in the absence of MIRI photometry. Objects marked with $^{\star}$ are LRD candidates \citep{Williams_2024, Gonzalez_2024, Witten_2026}; their SPS properties derived should be treated with caution (Section ~\ref{sec:detailed_comparison}).}
\end{deluxetable*}

\begin{acknowledgments}
RJ, YW, and PB acknowledge the support of the Department of Atomic Energy, Government of India, under the project title ``Next Generation Instrumentation for Radio Astronomy'', UID number RTI4017. CNAW acknowledges support from the NIRCam Science Team contract to the University of Arizona, NAS5-02105 and the grant 80NSSC22K1293 from NASA Goddard Space Flight Center to the University of Arizona. AJB acknowledges funding from the "FirstGalaxies" Advance Grant from the European Research Council (ERC) under the European Union's Horizon 2020 reasearch and innovation program (Grant agreement No. 789056). All of us thank Themiya Nanayakkara and Joss Bland-Hawthorn for their helpful suggestions.
\end{acknowledgments}

\facilities{HST(ACS, WFC3IR), JWST(NIRCam), JWST(MIRI), NASA(ADS)}

\software{astropy \citep{Astropy2013, Astropy2018, astropy2022},
          numpy \citep{numpy}, 
          matplotlib \citep{matplotlib},
          TOPCAT \citep{TOPCAT2005}
          }

\appendix
\section{Effects of broad-band and the number of medium-band filters}
\label{appendix:appendix}
To compare the effects of broad- and medium-band data on derived stellar masses, we also carried out SED modeling for the objects in our sample using only broad-band data, with and without MIRI photometry. We find that the stellar masses are systematically shifted towards lower masses when including MIRI photometry compared to only using broad-band NIRCam data. However, this effect is only significant in the mass range of ($8.5 < \log_{10}(M_\star / M_\odot) < 9.5$) and not for the more massive end of the galaxy population. While plotting the difference in stellar masses wMIRI and w/oMIRI (Fig. ~\ref{fig:compare}) for broad-band data, we find that the scatter in estimated masses is considerably larger compared to when we include medium-band photometry in the SED modeling. If only broad-band data are used, we find that a significant amount of positive scatter in the stellar masses, implying that wMIRI-derived stellar masses are larger than w/oMIRI stellar masses. When NIRCam medium-band data are included  in the SED modeling, we find a negative scatter that affects mainly larger w/oMIRI stellar masses. In this case, our results differ from \citet{Tao_Wang_2025}, where they report a decrease in stellar masses when including MIRI photometry and only NIRCam broad-band data.

\section{Data products}
\label{appendix:data_products}

We provide our data products in the Zenodo repository at \url{https://doi.org/10.5281/zenodo.25562625}.

We provide our full catalog of sources cross-matched within a separation radius of 0.5 arcsec in \texttt{JADES\_SMILES\_cross\_matched\_eazy\_photoz.fits}. We provide the JADES DR5 NIRCam IDs and SMILES DR1 MIRI IDs for all the sources, along with their NIRCam and MIRI RA and Dec values. This catalog also provides our EAZY outputs, containing the maximum-likelihood redshift and its $\chi^2$, along with different quantiles of the EAZY redshift posterior. It also lists the number of filters used in deriving the photometric redshifts and the number of peaks in the photometric redshift posterior for each object.

In the catalogs \texttt{withMIRI\_BAGPIPES\_output.fits} and \texttt{withoutMIRI\_BAGPIPES\_output.fits}, we provide the BAGPIPES outputs for the wMIRI and w/oMIRI cases, respectively, for the 3022 sources with successful EAZY fits, using the EAZY redshifts as input redshifts. These catalogs are in the standard BAGPIPES output format \citep{Carnall_2018}. We also provide BAGPIPES output catalogs for the 364 galaxies with robust spectroscopic redshifts from JADES DR4. The catalogs \texttt{withMIRI\_BAGPIPES\_output\_specz.fits} and \texttt{withoutMIRI\_BAGPIPES\_output\_specz.fits} contain the BAGPIPES outputs for the wMIRI and w/oMIRI cases, respectively. We always use the BAGPIPES-derived quantities from these catalogs for galaxies with robust spectroscopic redshifts.

\begin{figure*}
  \centering
  \includegraphics[width=0.7\textwidth]{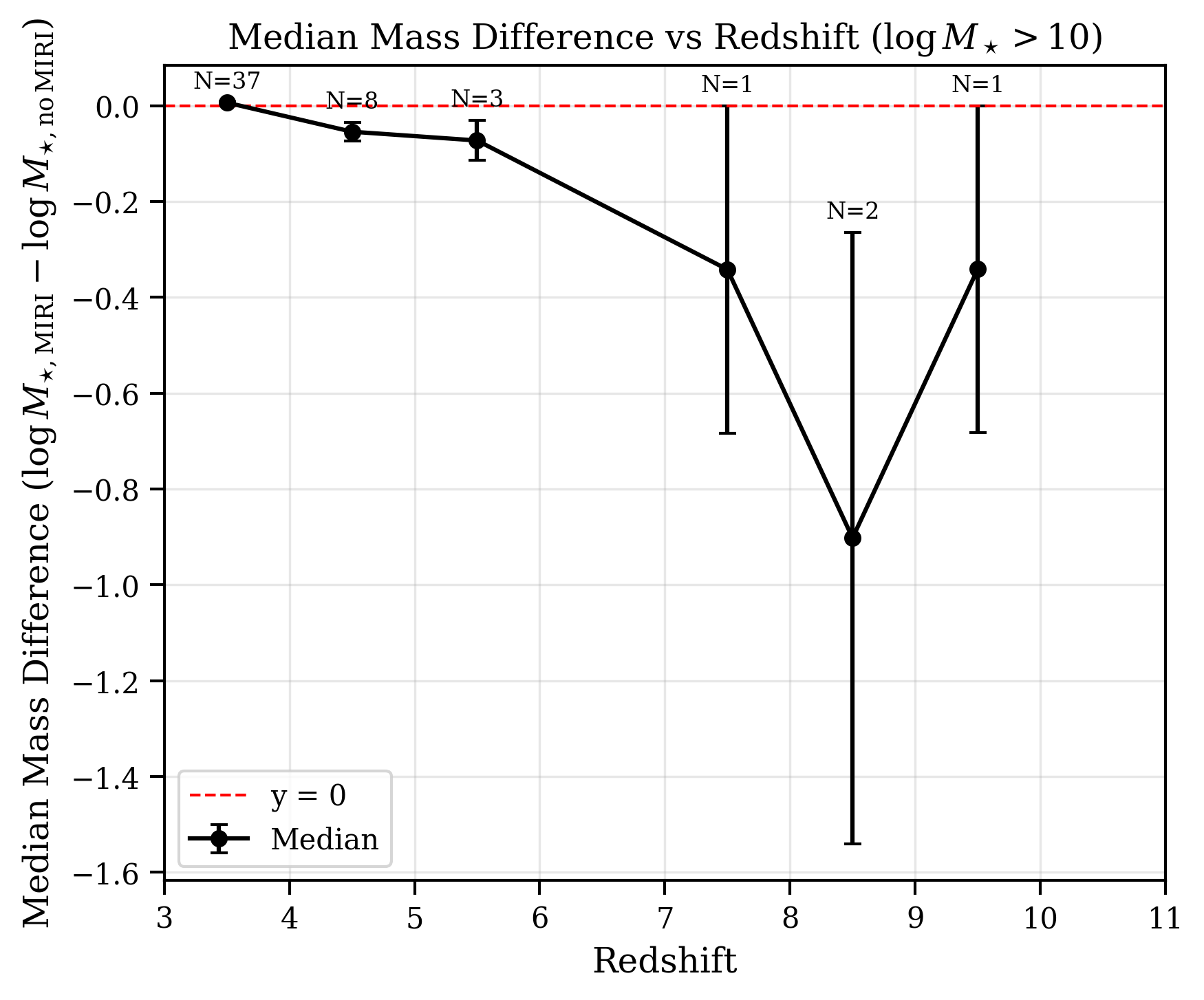}
  \caption{This plot shows the median difference in the logarithm of stellar masses (wMIRI - w/oMIRI) for galaxies with their w/oMIRI stellar masses of $\log(M_\star/M_\odot) > 10$ in the redshift bins $\Delta z = 1$ for our sample. The horizontal red dashed line corresponds to a difference of 0 in the logarithm of stellar masses. We see that beyond redshift $z>6$ the median difference is always negative, showing that at these redshifts the derived stellar masses are overestimated in the absence of MIRI photometry. The error bars are the Poisson fractional error bars.}
  \label{fig:median_z}
\end{figure*}

\begin{figure*}
  \centering
  \includegraphics[width=0.95\textwidth]{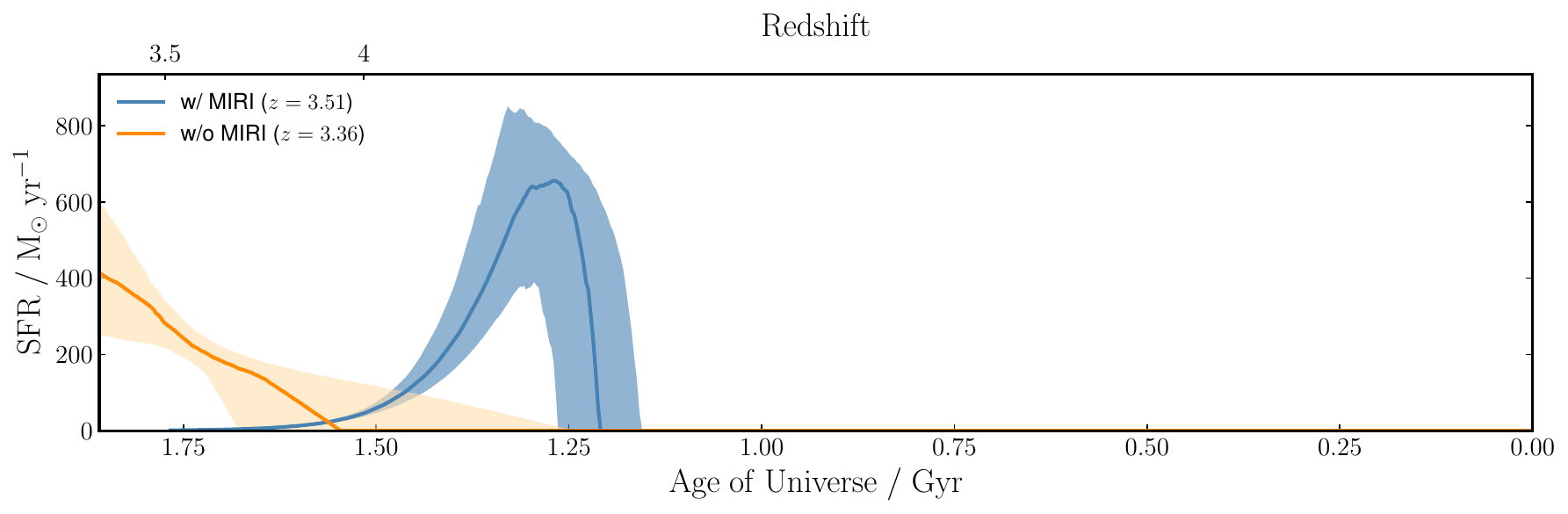}
  \includegraphics[width=0.95\textwidth]{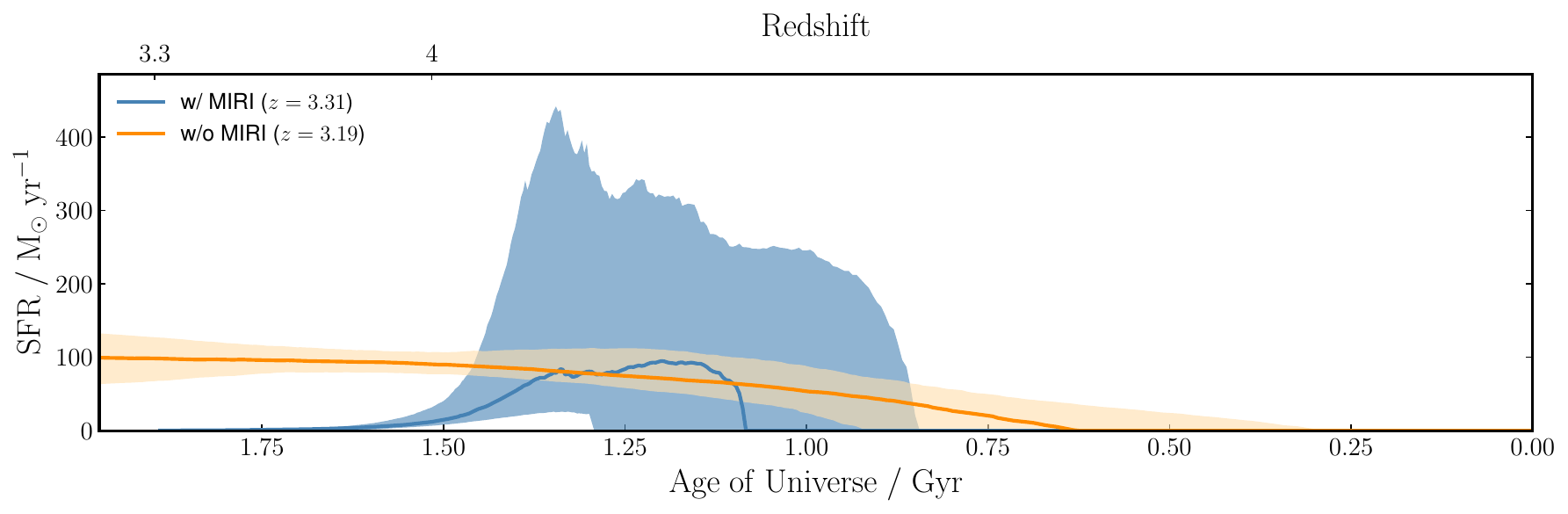}
  \caption{This figure shows the SFH modeled by BAGPIPES for the objects with JADES DR5 IDs of 173459 and 214075 with and without including MIRI photometry. The solid blue and orange lines show the output model SFH for the wMIRI and w/oMIRI cases, respectively. The blue and orange shaded regions show the 16th-84th percentile range of the model SFH for the wMIRI and w/oMIRI cases, respectively.}
  \label{fig:sfh_214075_173459}
\end{figure*}

\bibliography{sample701}{}
\bibliographystyle{aasjournalv7}



\end{document}